\documentclass[12pt]{article}

\usepackage[letterpaper,margin=1in]{geometry}
\usepackage[utf8]{inputenc}
\usepackage[T1]{fontenc}
\usepackage{lmodern}
\usepackage{amsmath,amssymb,amsthm}
\usepackage{natbib}
\usepackage{graphicx}
\usepackage{paralist}
\usepackage{float}
\usepackage{accents}
\usepackage{color}
\usepackage{bm}
\usepackage{lscape}
\usepackage{longtable}
\usepackage{booktabs}
\usepackage{tikz}
\usetikzlibrary{positioning}
\usepackage{dsfont}
\usepackage{setspace}
\usepackage[colorlinks=true,linkcolor=blue,citecolor=blue,urlcolor=blue]{hyperref}

\newcommand{\eps}{{\varepsilon}}
\renewcommand{\phi}{\varphi}
\renewcommand{\theta}{\vartheta}
\newcommand{\R}{\mathbb{R}}
\newcommand{\Z}{\mathbb{Z}}
\newcommand{\N}{\mathbb{N}}
\newcommand{\pr}{\mathbb{P}}
\newcommand{\ex}{\mathbb{E}}
\newcommand{\var}{\textnormal{Var}}
\newcommand{\cov}{\textnormal{Cov}}

\newcommand{\Nc}{\mathcal{N}}

\newcommand{\Ec}{\mathcal{E}}

\newcommand{\diff}{{\,\mathrm{d}}}

\newcommand{\convw}{\rightsquigarrow}
\newcommand{\convp}{\stackrel{\pr}{\longrightarrow}}
\newcommand{\C}{C([0, 1])}
\newcommand{\ATT}{\pi}
\newcommand{\id}{\mathds{1}}

\newcommand{\Tc}{\mathcal{T}}
\newcommand{\Tb}{\mathbf{T}}
\newcommand{\Sc}{\mathcal{S}}
\newcommand{\Ac}{\mathcal{A}}
\newcommand{\Kc}{\mathcal{K}}
\newcommand{\Qc}{\mathcal{Q}}
\newcommand{\Spre}{\mathcal{S}_{\mathrm{pre}}}
\newcommand{\Spost}{\mathcal{S}_{\mathrm{post}}}
\newcommand{\Tpre}{\mathcal{T}_{\mathrm{pre}}}
\newcommand{\Gp}{\mathbb{G}}
\newcommand{\Wb}{\mathbb{W}}
\newcommand{\Bb}{\mathbb{B}}
\newcommand{\NF}{\mathrm{N}_{F}}
\newcommand{\RMS}{\mathrm{RMS}}
\newcommand{\BL}{\mathrm{BL}_1}
\newcommand{\prs}{\pr^{*}}
\newcommand{\exs}{\ex^{*}}
\newcommand{\norm}[1]{\lVert #1\rVert}

\DeclareMathOperator{\sgn}{sgn}
\DeclareMathOperator{\dist}{dist}

\theoremstyle{plain}
\newtheorem{theorem}{Theorem}
\newtheorem{lemma}[theorem]{Lemma}
\newtheorem{proposition}[theorem]{Proposition}
\newtheorem{corollary}[theorem]{Corollary}

\theoremstyle{definition}
\newtheorem{assumption}[theorem]{Assumption}

\newtheorem{algo}[theorem]{Algorithm}

\theoremstyle{remark}
\newtheorem{remark}[theorem]{Remark}

\title{Functional Difference-in-Differences}
\author{%
  Florian Heinrichs\\
  {\normalsize FH Aachen -- University of Applied Sciences}\\
  {\normalsize\texttt{f.heinrichs@fh-aachen.de}}
  \and
  Martin Schumann\\
  {\normalsize Maastricht University}\\
  {\normalsize\texttt{m.schumann@maastrichtuniversity.nl}}\\
  {\normalsize Corresponding author}
}
\date{}

\begin{document}

\maketitle

\begin{abstract}
We develop difference-in-differences methods for panel data with curve-valued outcomes. In the canonical simultaneous-adoption design, the functional average treatment effect on the treated is identified under parallel trends imposed pointwise along the curve, and the estimator coincides with the usual two-way fixed effects event-study regression run at every point of the curve. We establish a function-valued central limit theorem for the multi-period event-study process and construct multiplier-bootstrap simultaneous confidence bands. To assess parallel trends, we extend equivalence tests for pre-trends from scalars to curves, allowing researchers to test whether placebo deviations are negligible in the supremum, mean, or root-mean-square norm. The asymptotic theory remains valid when curves are observed on a discrete grid with measurement error after Nadaraya-Watson smoothing. Monte Carlo experiments and an application to London household half-hourly load curves around a time-of-use tariff illustrate the methods. A supplement illustrates staggered cohort contrasts of state wage quantile curves.
\end{abstract}


\section{Introduction} \label{sec:intro}

Outcomes in many quasi-experiments are curves, e.g., daily load profiles, wage distributions by bin or quantile, or pollution over the hours of the day. The economically relevant object is often the shape of the effect along that curve, not a single average. Applied work already estimates that object by running difference-in-differences (DiD) or event-study regressions at every grid point and plotting the resulting coefficients with pointwise confidence intervals. Leading examples include employment effects by wage bin throughout the wage distribution \citep{cengiz2019} and hour-by-hour electricity savings \citep{boomhower2020}. Those point estimates are the right building blocks, and the papers that use them are often careful about aggregated scalar summaries. The open problem is inference for the curve itself. A collection of pointwise intervals does not control coverage for the whole path, so statements about where along the curve the effect is nonzero, or that effects are significant throughout a region, are not justified by a pointwise plot. In our Monte Carlo experiments in a stylized design modeled on this setting, the true post-treatment process lies inside the pointwise envelope in fewer than half of replications. Pre-trend diagnostics face a parallel problem. Tests that placebo coefficients equal exactly zero are fragile, because small but economically negligible deviations reject with probability tending to one, while economically large localized deviations may go undetected if attention is restricted to a scalar summary \citep{roth2022pretest,dette2024testing}.

This paper develops DiD methods for panel data with simultaneous treatment adoption in which each unit-period outcome is a random function $Y_{i,t}\in C([0,1])$. Identification rests on the usual DiD assumptions imposed at every point of the curve. The resulting estimands are functional average treatment effects on the treated (FATTs) after treatment, and placebo curves before treatment. Under these conditions, the estimator is the familiar sample DiD contrast, computed pointwise along the curve, or, equivalently, the vector of coefficients from the standard two-way fixed effects (TWFE) event-study regression run at each $x\in[0,1]$. What changes relative to the scalar case is inference for the estimated curve.

Our contribution is threefold. First, we prove a function-valued central limit theorem for the multi-period event-study process in the space of continuous functions on the product of event times and the curve domain, and we construct multiplier-bootstrap simultaneous confidence bands and uniform tests that respect dependence along the curve and across periods. These bands are the natural counterpart of the pointwise TWFE intervals already reported in applied work. Relative to the two-period, covariate-adjusted functional ATT of \citet{nie2026semiparametric}, who also obtain simultaneous bands for a single contrast, our bands apply to the full event-study collection of treatment and placebo curves that parallel-trends diagnostics require. The Monte Carlo experiments in Section~\ref{sec:simulations} confirm that the bootstrap bands attain near-nominal coverage, whereas the pointwise envelope does not. Second, we extend the pre-trend equivalence tests of \citet{dette2024testing} from scalars to curves. Instead of testing that placebo effects are exactly zero, we test that they are smaller than a researcher-chosen threshold in the supremum, mean, or root-mean-square norm, and we report the smallest thresholds for which equivalence can be established. Third, we allow for curves observed on a discrete grid with measurement error. We show that, leveraging the cross-sectional dimension, Nadaraya-Watson smoothing of the unit-level curves leaves the asymptotic theory for the DiD contrasts unchanged on the interior of the domain. The practical message is that the point estimates researchers already compute by running TWFE event studies grid point by grid point are the right ones. The paper supplies simultaneous bands and equivalence-based diagnostics for the full placebo curves in the multi-period design. The theory is developed for a single treatment adoption date. With a never-treated group, the same construction applies to cohort-specific contrasts \citep{callaway2021difference,sun2021estimating}. Supplement~\ref{sec:emp_cengiz} illustrates simultaneous bands against pointwise intervals for those contrasts.

A growing literature studies causal effects on functional or distributional outcomes, but under designs that differ from multi-period DiD. \citet{ecker2024causal} and \citet{testa2025doubly} define functional average treatment effects and obtain simultaneous bands under selection on observables. Related work for distributions and metric-space outcomes uses unconfoundedness or synthetic controls \citep{lin2023causal,gunsilius2023distributional,kurisu2025geodesicSC}. These papers motivate functional estimands, including the Wasserstein interpretation of averaged quantile functions used below, yet they do not identify event-study curves under parallel trends. Empirical FDA applications such as \citet{fontana2019functional} fit functional regressions to load curves with before-after contrasts, but without ATT identification, simultaneous bands, or formal pre-trend tests. \citet{kurisu2025geodesic} develop geodesic DiD for outcomes in geodesic metric spaces via Fr\'echet means and geodesic transport, with staggered-adoption extensions. When outcomes are quantile functions the geometry is related to ours, but the focus is metric-space estimation rather than the Euclidean TWFE event study and bootstrap bands that applied researchers already run pointwise. \citet{fang2025making} take a functional view of classical event-study plots for \emph{scalar} panel outcomes $Y_{i,t}\in\R$, treating the event-time path as a continuous process and constructing honest simultaneous bands with equivalence testing along event time. Their functional argument is event time. Here, each period already yields a curve $Y_{i,t}(\cdot)$, and inference concerns a collection of curves indexed by both event time and the within-period argument.
\citet{nie2026semiparametric} study a single before/after functional ATT under conditional parallel trends, estimated by an efficient, cross-fitted doubly robust procedure. Their approach requires ``ultra-dense'' curve observations so that maximum error from reconstructing the curve from discrete noisy points is $o_{\pr}(n^{-1/2})$. In contrast, we study the multi-period TWFE event-study process already used in applied work, with simultaneous bands for the full collection of treatment and placebo curves and functional equivalence tests for pre-trends.

Section~\ref{sec:method} develops identification, estimation, asymptotics, bootstrap bands, equivalence tests, and discrete observation. Section~\ref{sec:simulations} reports Monte Carlo evidence. Section~\ref{sec:empirical} illustrates the methods with London household half-hourly load curves around a time-of-use tariff. Section~\ref{sec:conclusion} concludes. Proofs are collected in Supplement~\ref{sec:proof}. The supplement also collects the baseline DGP calibration together with additional simulation results and an  illustration of staggered cohort contrasts with a comparison of pointwise intervals with simultaneous bands.

\section{Methodology} \label{sec:method}

This section develops DiD methods for outcomes that are curves. Section~\ref{sec:setup} states the identifying assumptions, which are the familiar DiD assumptions imposed at every point of the curve. Section~\ref{sec:estimation} shows that the functional event-study estimator is the usual event-study two-way fixed effects (TWFE) regression, run pointwise along the curve. What changes compared to the scalar case is inference. The estimator is a random function, and statements that hold simultaneously along the curve require a function-valued central limit theorem (Section~\ref{sec:asymptotics}) and a bootstrap that respects the dependence along the curve (Section~\ref{sec:bootstrap}). Section~\ref{sec:equivalence} develops functional versions of the equivalence tests for pre-trends of \citet{dette2024testing}, and Section~\ref{sec:discrete} treats curves that are observed on a grid and with measurement error. All proofs are deferred to Supplement~\ref{sec:proof}.

\subsection{Setup and identification} \label{sec:setup}

We observe a balanced panel of curves $Y_{i,t}\in\C$ for units $i=1,\dots,n$ and periods $t=1,\dots,T$. For example, $Y_{i,t}(x)$ may be the electricity demand of household $i$ on day $t$ at time of day $x$, or the $x$-quantile of the wages in region $i$ in year $t$ (Remark~\ref{ex:quantile}). Without loss of generality, the curves are defined on $[0,1]$, if necessary after rescaling. All results hold for any compact interval instead of $[0,1]$.

Let $G_i\in\{0,1\}$ indicate that unit $i$ belongs to the treatment group, and let $p = \pr(G_i = 1)$. Treated units simultaneously receive the treatment after period $t^*\in\{1,\dots,T-1\}$, and the units of the control group remain untreated during the observation period. We further adopt the usual convention that the last pre-treatment period $t^*$ serves as the base period. We write
\[
\Spre=\{1,\dots,t^*-1\},\qquad \Spost=\{t^*+1,\dots,T\},\qquad \Sc=\Spre\cup\Spost
\]
for the pre-treatment periods, the post-treatment periods, and all periods except the base period. Let $Y_{i,t}^{(1)},Y_{i,t}^{(0)}\in\C$ denote the potential outcome curves of unit $i$ in period $t$ under adoption after $t^*$ and under no treatment, respectively. The target is the \emph{functional average treatment effect on the treated} (FATT)
\begin{equation*}
	\ATT_t(x)=\ex\bigl[Y^{(1)}_{i,t}(x)-Y^{(0)}_{i,t}(x)\,\big|\,G_i=1\bigr],\qquad x\in[0,1],\ t\in\Spost .
\end{equation*}
Define
\begin{equation}\label{eq:Delta}
	\Delta_{i,s}=Y_{i,s}-Y_{i,t^*},\qquad \mu_{g,s}(x)=\ex[\Delta_{i,s}(x)\mid G_i=g],\qquad g\in\{0,1\},\ s\in\Sc,
\end{equation}
i.e., the changes of the curves relative to the base period and their group means. The population event-study coefficients are the pointwise DiD contrasts
\begin{equation*}\label{eq:theta}
	\theta_s(x)=\mu_{1,s}(x)-\mu_{0,s}(x),\qquad x\in[0,1],\ s\in\Sc ,
\end{equation*}
and we write $\theta=(\theta_s)_{s\in\Sc}$. For $s\in\Spre$, the functions $\theta_s$ are typically referred to as \emph{placebo effects}.

\begin{assumption}[Identification] \label{ass:identification}
	For all $x\in[0,1]$ and $t=1,\dots,T$, we assume that the following conditions hold:
	\begin{enumerate}[(i)]
		\item (Overlap) $p\in(0,1)$.
		\item (Stable unit treatment value) $Y_{i,t}(x)=G_iY^{(1)}_{i,t}(x)+(1-G_i)Y^{(0)}_{i,t}(x)$.
		\item (No anticipation) $\ex[Y^{(1)}_{i,t}(x)-Y^{(0)}_{i,t}(x)\mid G_i=1]=0$ for all $t\le t^*$.
		\item (Functional parallel trends) $\ex[Y^{(0)}_{i,t}(x)\!-\!Y^{(0)}_{i,t^*}(x)\mid G_i=1]\!=\!\ex[Y^{(0)}_{i,t}(x)\!-\!Y^{(0)}_{i,t^*}(x)\mid G_i=0]$.
	\end{enumerate}
\end{assumption}

Assumption~\ref{ass:identification} consists of the assumptions of the canonical DiD model, imposed separately at every point $x$ of the curve. Functional parallel trends requires that, in the absence of the treatment, the mean curves of both groups would have changed in the same way between $t^*$ and $t$. In the example, the average load profiles of treated and control households would have shifted by the same amount at every time of the day. Neither the levels nor the shapes of the curves are restricted, and the treatment effects may be arbitrarily heterogeneous across units and along the curve. Parallel trends hold, for instance, if $Y^{(0)}_{i,t}(x)=\alpha_i(x)+\lambda_t(x)+\eta_{i,t}(x)$ with unit effects $\alpha_i$ that may be correlated with $G_i$ and $\ex[\eta_{i,t}(x)\mid G_i]=0$; such a model is, however, not needed. As in the augmented parallel trends assumption of \citet{dette2024testing}, (iv) is imposed for all periods. Identification of $\ATT_s$ only requires (iv) for $t\in\Spost$, whereas (iv) for $t\in\Spre$ yields testable implications, which we exploit in Section~\ref{sec:equivalence}.

\begin{proposition}[Identification] \label{prop:identification}
	Let Assumption~\ref{ass:identification}(i)-(iii) hold and define the deviations from parallel trends
	\[
	b_s(x)=\ex[Y^{(0)}_{i,s}(x)-Y^{(0)}_{i,t^*}(x)\mid G_i=1]-\ex[Y^{(0)}_{i,s}(x)-Y^{(0)}_{i,t^*}(x)\mid G_i=0],\qquad s\in\Sc,\ x\in[0,1].
	\]
	Then $\theta_s=\ATT_s+b_s$ for $s\in\Spost$ and $\theta_s=b_s$ for $s\in\Spre$. In particular, under Assumption~\ref{ass:identification}(i)-(iv),
	\begin{equation*}
		\theta_s(x)=\ATT_s(x)\quad (s\in\Spost),\qquad \theta_s(x)=0\quad (s\in\Spre),\qquad x\in[0,1].
	\end{equation*}
\end{proposition}

The first part of Proposition~\ref{prop:identification} clarifies the role of the placebo coefficients. Without any further modeling assumption, $\theta_s$, $s\in\Spre$, measure the deviations from parallel trends before the treatment. This is the basis of the pre-trend analysis in Section~\ref{sec:equivalence}.

\begin{remark}[Quantile functions] \label{ex:quantile}
	Often, the outcome of a unit is itself a distribution, e.g., the distribution of the wages of the workers in region $i$ in year $t$, or of the test scores of the students in school $i$ in year $t$. 
	Such outcomes fit into our framework by taking the quantile function as the curve, $Y_{i,t}(x)=F_{i,t}^{-1}(x)$, which describes the distribution of the outcome within unit $i$ in period $t$ through its quantiles. Here $F_{i,t}$ is the distribution function, and the quantile level $x$ is restricted to an interval $[\eps,1-\eps]$, e.g., $[0.05,0.95]$, as extreme quantiles may be unbounded.
	 Then $\ATT_t(x)$ is the average effect of the treatment on the $x$-quantile of the outcome distributions of the treated units, and $\theta_s(x)$ is the difference-in-differences of the average $x$-quantiles of the two groups. The average of quantile functions is the quantile function of the Wasserstein barycenter of the underlying distributions \citep{panaretos2020invitation}, so that functional parallel trends states that, in the absence of the treatment, the average distributions of both groups, in the Wasserstein sense, would have changed in the same way at every quantile level. Integrating over $x$ shows that functional parallel trends implies the conventional parallel trends assumption for the (trimmed) means of the units' outcome distributions, whose event-study coefficients are $(1-2\eps)^{-1}\int_\eps^{1-\eps}\theta_s(x)\diff x$. Thus, $\ATT_t(x)$ averages, over the treated units, the effects on their own $x$-quantiles. It thus differs from the quantile treatment effect on the treated \citep{athey2006identification,callaway2019quantile}, which compares quantiles of the pooled distribution of the outcomes of all treated individuals with and without the treatment, and which is identified under different, distributional assumptions. Averaged quantile functions are also used by \citet{gunsilius2023distributional} to construct the counterfactual distribution of a single treated unit in distributional synthetic controls, and $\ATT_t(x)$ is the panel-data analogue, for the treated units, of the average causal effect of \citet{lin2023causal} under unconfoundedness. Regularity conditions and the estimation of the quantile functions from the observations within the units are discussed in Remark~\ref{rem:fclt}(d).
\end{remark}

\subsection{Estimation: the functional event study} \label{sec:estimation}

Let $n_g=\sum_{i=1}^n\id(G_i=g)$, $\hat p=n_1/n$, and let $\bar\Delta_{g,s}=n_g^{-1}\sum_{i:G_i=g}\Delta_{i,s}$ denote the group means of the changes in \eqref{eq:Delta}. The estimator of $\theta_s$ is the sample DiD contrast, computed at every point of the curve,
\begin{equation}\label{eq:estimator}
	\hat\theta_s(x)=\bar\Delta_{1,s}(x)-\bar\Delta_{0,s}(x)
	=\frac{1}{n_1}\sum_{i:G_i=1}\bigl(Y_{i,s}(x)-Y_{i,t^*}(x)\bigr)-\frac{1}{n_0}\sum_{i:G_i=0}\bigl(Y_{i,s}(x)-Y_{i,t^*}(x)\bigr),
\end{equation}
$s\in\Sc$, $x\in[0,1]$. This is well-defined whenever $n_0,n_1\ge1$, an event whose probability tends to one. The sampling variability of $\hat\theta$ is governed by the covariance kernels of the changes within the two groups,
\begin{equation}\label{eq:kernels}
	C_g^{(s,s')}(x,y)=\cov\bigl(\Delta_{i,s}(x),\Delta_{i,s'}(y)\mid G_i=g\bigr),\qquad g\in\{0,1\},\ s,s'\in\Sc,\ x,y\in[0,1],
\end{equation}
which exist under Assumption~\ref{ass:sampling} below. Conditionally on $G_1,\dots,G_n$, the changes $\Delta_i=(\Delta_{i,s})_{s\in\Sc}$ of different units are independent, so that, on the event $\{n_0,n_1\ge1\}$,
\begin{equation}\label{eq:condvar}
	\var\bigl(\hat\theta_s(x)\mid G_1,\dots,G_n\bigr)=\frac{C_1^{(s,s)}(x,x)}{n_1}+\frac{C_0^{(s,s)}(x,x)}{n_0}.
\end{equation}
This variance is unknown. Replacing $C_g$ by the empirical covariance kernels
\[
\hat C_g^{(s,s')}(x,y)=\frac{1}{n_g}\sum_{i:G_i=g}\bigl(\Delta_{i,s}(x)-\bar\Delta_{g,s}(x)\bigr)\bigl(\Delta_{i,s'}(y)-\bar\Delta_{g,s'}(y)\bigr)
\]
yields the variance estimator $\hat\sigma^2_s(x)/n$, where
\begin{equation}\label{eq:sigmahat}
	\hat\sigma_s^2(x)=\frac{\hat C^{(s,s)}_1(x,x)}{\hat p}+\frac{\hat C^{(s,s)}_0(x,x)}{1-\hat p}=\frac1n\sum_{i=1}^n\hat\psi_{i,s}(x)^2,
\end{equation}
with the estimated influence functions
\begin{equation}\label{eq:influence}
	\hat\psi_i=\frac{G_i}{\hat p}\bigl(\Delta_i-\bar\Delta_1\bigr)-\frac{1-G_i}{1-\hat p}\bigl(\Delta_i-\bar\Delta_0\bigr),\qquad i=1,\dots,n,
\end{equation}
and $\bar\Delta_g=(\bar\Delta_{g,s})_{s\in\Sc}$. Thus, $\hat\sigma_s(x)/\sqrt n$ is the (estimated) standard error of $\hat\theta_s(x)$, and $\hat\sigma^2_s(x)$ is a consistent estimator of the asymptotic variance $\sigma^2_s(x)$ of $\sqrt n\,\hat\theta_s(x)$ given in Section~\ref{sec:asymptotics}.

\begin{proposition}[Functional event-study regression] \label{prop:twfe}
	Fix $x\in[0,1]$ and consider the event-study regression
	\begin{equation}\label{eq:twfe}
		Y_{i,t}(x)=\alpha_i(x)+\lambda_t(x)+\sum_{s\in\Sc}\beta_s(x)\,G_iD_s(t)+u_{i,t}(x),\qquad i=1,\dots,n,\ t=1,\dots,T,
	\end{equation}
	with unit effects $\alpha_i(x)$, period effects $\lambda_t(x)$ and $D_s(t)=\id(s=t)$.
	\begin{enumerate}[(a)]
		\item The TWFE estimator $(\hat\beta_s(x))_{s\in\Sc}$ in \eqref{eq:twfe}, equivalently, pooled OLS after double demeaning, coincides with $(\hat\theta_s(x))_{s\in\Sc}$.
		\item The cluster-robust (CR0) variance estimator of $\hat\beta_s(x)$ with clusters at the unit level equals $\hat\sigma_s^2(x)/n$. 
	\end{enumerate}
\end{proposition}

\begin{remark} \label{rem:twfe}
	\begin{enumerate}[(a)]
		\item By Proposition~\ref{prop:twfe}, the estimator is exactly what applied researchers obtain by running their standard event-study regression separately at every point of the curve (e.g., hour by hour), including the usual unit-clustered standard errors (up to finite-sample degrees-of-freedom corrections). The functional perspective adds inference that holds simultaneously along the curve (Sections~\ref{sec:asymptotics}-\ref{sec:equivalence}) and a principled treatment of discretely observed, noisy curves (Section~\ref{sec:discrete}).
		\item Pooled specifications are linear combinations of the event-study coefficients. For instance, the static regression with the single treatment regressor $G_i\id(t>t^*)$ (and unit and period effects) yields
		\[
		\hat\beta^{\mathrm{pool}}(x)=\frac{1}{|\Spost|}\sum_{s\in\Spost}\hat\theta_s(x)-\frac{1}{t^*}\sum_{s\in\Spre}\hat\theta_s(x).
		\]
		All results below carry over to such estimators by the continuous mapping theorem; see Corollary~\ref{cor:functionals}.
		\item From the perspective of functional data analysis (FDA), $\hat\theta_s$ is the difference between the sample means of the random functions $\Delta_{i,s}$ in two independent samples, i.e., the classical two-sample problem for functional data \citep{horvath2012inference}. The panel structure only enters through the dependence between the components $\Delta_{i,s}$, $s\in\Sc$, of a given unit. For this reason, tools from FDA, such as simultaneous confidence bands \citep{degras2011simultaneous,cao2012simultaneous} and presmoothing of discretely observed curves \citep{zhang2007statistical} can be used for DiD with functional outcomes.
	\end{enumerate}
\end{remark}

\begin{remark}[Staggered adoption] \label{rem:staggered}
	With staggered adoption and a never-treated group, the cohort-specific contrasts of \citet{callaway2021difference} and \citet{sun2021estimating}, $\theta_{r,s}=\ex[Y_{i,s}-Y_{i,r-1}\mid\text{cohort }r]-\ex[Y_{i,s}-Y_{i,r-1}\mid\text{never treated}]$, are again differences of group means of within-unit changes of the curves. They are estimated by the corresponding sample contrasts, with influence functions given by the multi-group analogues of \eqref{eq:psi}. Simultaneous bands and equivalence tests can then be computed from the same unit-level multiplier bootstrap as in Algorithm~\ref{alg:multiplier}, with the index set enlarged to the relevant cohort-period pairs. Supplement~\ref{sec:emp_cengiz} illustrates this construction; we do not develop a separate staggered asymptotic theory here.
\end{remark}

\subsection{Asymptotic theory} \label{sec:asymptotics}

We consider short panels, where $n\to\infty$ with $T$ fixed. Let $\Tc=\Sc\times[0,1]$ and identify $\C^{|\Sc|}$ with the space $C(\Tc)$ of continuous functions $f=(f_s(x))_{(s,x)\in\Tc}$, equipped with the supremum norm $\norm{f}_\infty=\max_{s\in\Sc}\sup_{x\in[0,1]}|f_s(x)|$. For $\Ac\subseteq\Tc$ we write $\norm{f}_{\Ac}=\sup_{(s,x)\in\Ac}|f_s(x)|$.

\begin{assumption}[Sampling and regularity] \label{ass:sampling}\hfill
	\begin{enumerate}[(i)]
		\item For $i=1,\dots,n$, the vectors $(Y_{i,1},\dots,Y_{i,T},G_i)$ are independent and identically distributed.
		\item There exist $\gamma\in(0,1]$ and random variables $M_i$ with $\ex[M_i^2]<\infty$ such that $|Y_{i,t}(x)-Y_{i,t}(y)|\le M_i|x-y|^\gamma$ for all $x,y\in[0,1]$ and $t=1,\dots,T$. Moreover, $\ex[Y_{i,t}(0)^2]<\infty$ for $t=1,\dots,T$.
	\end{enumerate}
\end{assumption}
Under Assumption~\ref{ass:sampling}, the covariance kernels \eqref{eq:kernels} are well-defined and continuous. Let
\[
\sigma^2_s(x)=\frac{C_1^{(s,s)}(x,x)}{p}+\frac{C_0^{(s,s)}(x,x)}{1-p}
\]
denote the asymptotic variance of $\sqrt n\,\hat\theta_s(x)$, which is the limit of $n$ times the conditional variance \eqref{eq:condvar}. The following assumption ensures that it is non-degenerate.

\begin{assumption}[Non-degeneracy] \label{ass:nondeg}
	For a given closed set $\Ac\subseteq\Tc$, $\sigma_s(x)>0$ for all $(s,x)\in\Ac$.
\end{assumption}

\begin{theorem}[Function-Valued Central Limit Theorem] \label{thm:fclt}
	Let Assumption~\ref{ass:sampling} hold and $p\in(0,1)$. Let $\mu_g=(\mu_{g,s})_{s\in\Sc}$ and
	\begin{equation}\label{eq:psi}
		\psi_i=\frac{G_i}{p}\bigl(\Delta_i-\mu_1\bigr)-\frac{1-G_i}{1-p}\bigl(\Delta_i-\mu_0\bigr).
	\end{equation}
	Then, in $C(\Tc)$, with $\convw$ denoting weak convergence,
	\begin{equation}\label{eq:linearization}
		\sqrt n\bigl(\hat\theta-\theta\bigr)=\frac{1}{\sqrt n}\sum_{i=1}^n\psi_i+o_\pr(1)
		\qquad\text{and}\qquad
		\sqrt n\bigl(\hat\theta-\theta\bigr)\convw\Gp,
	\end{equation}
	where $\Gp=(\Gp_s(x))_{(s,x)\in\Tc}$ is a centered Gaussian process with continuous sample paths and covariance kernel
	\begin{equation}\label{eq:covariance}
		\cov\bigl(\Gp_s(x),\Gp_{s'}(y)\bigr)=\frac{C_1^{(s,s')}(x,y)}{p}+\frac{C_0^{(s,s')}(x,y)}{1-p}.
	\end{equation}
	Moreover, $\sup_{(s,x)\in\Tc}|\hat\sigma_s(x)-\sigma_s(x)|\to0$ almost surely.
\end{theorem}

\begin{remark} \label{rem:fclt}
	\begin{enumerate}[(a)]
		\item Apart from overlap, $p\in (0, 1)$, Theorem~\ref{thm:fclt} does not use Assumption~\ref{ass:identification}. The estimator $\hat\theta$ is asymptotically normal around $\theta$ in any case, and Assumption~\ref{ass:identification} only provides the causal interpretation of $\theta$ via Proposition~\ref{prop:identification}. In particular, the theorem also describes the placebo coefficients when parallel trends are violated, which is essential for the analysis of pre-trends in Section~\ref{sec:equivalence}.
		\item Assumption~\ref{ass:sampling}(i) allows for arbitrary dependence between the curves of a given unit, over the periods $t$ as well as along $x$, and for different distributions in the two groups. Dependence between units within clusters (e.g., regions) can be accommodated by treating i.i.d.\ clusters as the sampling units.
		\item Assumption~\ref{ass:sampling}(ii) is needed for the central limit theorem in $\C$. In contrast to Hilbert spaces, finite second moments $\ex[\norm{Y_{i,t}}_\infty^2]<\infty$ do not imply a central limit theorem in $\C$ \citep{ledoux1991probability}. The H\"older condition with a random, square-integrable constant is the classical sufficient condition of \citet{jain1975central}. It holds, for example, if the curves are continuously differentiable with $\ex[\norm{Y_{i,t}'}_\infty^2]<\infty$, where $Y'_{i,t}$ is the derivative with respect to $x$, and (with $\gamma<1/2$) for Brownian motion and many other Gaussian or diffusion-type processes. Results that are formulated in $L^2([0,1])$ rather than in $\C$, such as the RMS test in Section~\ref{sec:equivalence}, only require $\ex[\int_0^1Y_{i,t}(x)^2\diff x]<\infty$. Under more general entropy conditions, the central limit theorem holds even if the H\"older condition is not met \citep{heinrichs2026}.
		\item \emph{Quantile functions.} In Remark~\ref{ex:quantile}, Assumption~\ref{ass:sampling}(ii) holds on $[\eps,1-\eps]$ if $\ex[F^{-1}_{i,t}(\eps)^2]<\infty$ and the distributions $F_{i,t}$ have densities that are bounded from below by a random variable $c_i>0$ between their $\eps$- and $(1-\eps)$-quantiles, where $\ex[c_i^{-2}]<\infty$, because then $|F^{-1}_{i,t}(x)-F^{-1}_{i,t}(y)|\le|x-y|/c_i$. Gaps in the support of $F_{i,t}$, e.g., for discrete outcomes, lead to jumps of the quantile functions. They are excluded for the results in $\C$, but not for those in $L^2([0,1])$, such as the RMS test, which only require finite second moments and may use all quantile levels in $(0,1)$. In applications, $Y_{i,t}$ is the empirical quantile function of the $m_{i,t}$ observations within unit $i$ in period $t$, linearly interpolated between the order statistics, which satisfies Assumption~\ref{ass:sampling}(ii) if, e.g., the $m_{i,t}$ are bounded and $\ex[\int y^2\diff F_{i,t}(y)]<\infty$. As the units are independent, the results of Sections~\ref{sec:asymptotics}-\ref{sec:equivalence} apply to these curves, and the within-unit sampling variability is automatically accounted for by the standard errors and the bootstrap. The estimators then target the contrasts of the expected empirical quantile functions, which differ from the true quantiles by a bias of order $1/m_{i,t}$ for levels in $[\eps,1-\eps]$ if the densities are smooth. Hence, the within-unit sample sizes should be large compared with $\sqrt n$, as is typically the case, e.g., for a few dozen regions with thousands of workers each.
	\end{enumerate}
\end{remark}
Scalar summaries of the effect curves are often of interest, e.g., the daily effect $\int_0^1\ATT_s(x)\diff x$, the effect during the peak hours, or averages over several post-treatment periods. These are continuous linear functionals of $\theta$.

\begin{corollary}[Pointwise and aggregated effects] \label{cor:functionals}
	Let Assumption~\ref{ass:sampling} hold and $p\in(0,1)$.
	\begin{enumerate}[(a)]
		\item If $\sigma_s(x)>0$, then $\sqrt n\bigl(\hat\theta_s(x)-\theta_s(x)\bigr)/\hat\sigma_s(x)\convw\Nc(0,1)$.
		\item Let $L:C(\Tc)\to\R^k$ be continuous and linear. Then $\sqrt n\bigl(L(\hat\theta)-L(\theta)\bigr)\convw\Nc_k(0,\Sigma_L)$ with $\Sigma_L=\ex[L(\psi_i)L(\psi_i)^\top]$, and $\hat\Sigma_L=n^{-1}\sum_{i=1}^nL(\hat\psi_i)L(\hat\psi_i)^\top$ is a consistent estimator of $\Sigma_L$.
	\end{enumerate}
\end{corollary}

\subsection{Bootstrap inference: simultaneous confidence bands and tests} \label{sec:bootstrap}

The limiting process $\Gp$ depends on the unknown covariance kernel \eqref{eq:covariance}. For pointwise inference, plugging in $\hat\sigma_s(x)$ suffices (Corollary~\ref{cor:functionals}). Simultaneous inference along the curve, however, is based on statistics such as $\sup_x\sqrt n|\hat\theta_s(x)-\theta_s(x)|/\hat\sigma_s(x)$, whose limit distributions depend on the entire covariance kernel and are not available in closed form. One could estimate the covariance operator and simulate from the estimated Gaussian process, but this is cumbersome and requires additional choices (e.g., truncation of an eigen-expansion). Since the units are independent, a much simpler approach is available. Resampling at the level of the units preserves all dependence over the periods and along the curve. Hence, we use the multiplier (wild) bootstrap.

\begin{algo}[Multiplier bootstrap] \label{alg:multiplier}
	Choose a number of replications $B$. For $b=1,\dots,B$:
	\begin{enumerate}[(1)]
		\item Draw multipliers $\xi_1^{(b)},\dots,\xi_n^{(b)}$ independently of the data, i.i.d.\ with mean zero and variance one (e.g., standard normal or Rademacher variables).
		\item Compute
		\begin{equation}\label{eq:bootstrap}
			\hat\theta^{*(b)}=\frac1n\sum_{i=1}^n\xi^{(b)}_i\hat\psi_i
			=\frac{1}{n_1}\sum_{i:G_i=1}\xi_i^{(b)}\bigl(\Delta_i-\bar\Delta_1\bigr)-\frac{1}{n_0}\sum_{i:G_i=0}\xi_i^{(b)}\bigl(\Delta_i-\bar\Delta_0\bigr)
		\end{equation}
		and $Z^{*(b)}=\sqrt n\,\hat\theta^{*(b)}\in C(\Tc)$.
	\end{enumerate}
	The empirical distribution of $Z^{*(1)},\dots,Z^{*(B)}$ approximates the distribution of $\sqrt n(\hat\theta-\theta)$.
\end{algo}

\begin{remark}[Relation to the wild cluster bootstrap] \label{rem:wild}
	$\hat\theta+\hat\theta^{*}$ is exactly the estimate obtained from the (unrestricted) wild cluster bootstrap \citep{cameron2015practitioner} of the event-study regression~\eqref{eq:twfe} with clusters at the unit level, provided that the same multiplier $\xi_i$ is used for all periods and all points $x$ of unit $i$. The latter is what preserves the dependence along the curve. With Gaussian multipliers, $Z^*$ is, conditionally on the data, a centered Gaussian process with the empirical covariance kernel $n^{-1}\sum_{i}\hat\psi_{i,s}(x)\hat\psi_{i,s'}(y)$. The bootstrap thus simulates from the estimated covariance without estimating, truncating or diagonalizing a covariance operator. On a grid of $d$ points, the $B$ replications amount to a single product of a $B\times n$ and an $n\times d|\Sc|$ matrix. Alternatively, units can be resampled with replacement within each group (nonparametric bootstrap), which is consistent as well \citep{gine1990bootstrapping}.
\end{remark}

\begin{theorem}[Bootstrap validity] \label{thm:bootstrap}
	Let Assumption~\ref{ass:sampling} hold, $p\in(0,1)$, and let $\xi_1,\xi_2,\dots$ be i.i.d., independent of the data, with $\ex[\xi_1]=0$, $\var(\xi_1)=1$ and $\int_0^\infty\sqrt{\pr(|\xi_1|>u)}\diff u<\infty$. Then $Z^*=\sqrt n\,\hat\theta^*$ converges weakly to $\Gp$ conditionally on the data, in probability, i.e.,
	\[
	\sup_{h\in\BL(C(\Tc))}\bigl|\exs[h(Z^*)]-\ex[h(\Gp)]\bigr|\convp0,
	\]
	where $\exs$ denotes the expectation with respect to the multipliers given the data and $\BL(C(\Tc))$ is the set of functions $h:C(\Tc)\to[-1,1]$ with $|h(f)-h(g)|\le\norm{f-g}_\infty$.
\end{theorem}

For a set $\Sc_0\subseteq\Sc$ of periods (typically $\Sc_0=\Spost$), let $\Tc_0=\Sc_0\times[0,1]$ and let $\hat c_{1-\alpha}$ denote the conditional $(1-\alpha)$-quantile of
\[
\max_{s\in\Sc_0}\sup_{x\in[0,1]}\frac{|Z^*_s(x)|}{\hat\sigma_s(x)}
\]
given the data, which is approximated by the empirical quantile over the bootstrap replications. The simultaneous confidence band for $(\theta_s)_{s\in\Sc_0}$ is
\begin{equation*}\label{eq:band}
	\hat{\mathcal{B}}_{s}(x)=\Bigl[\hat\theta_s(x)-\hat c_{1-\alpha}\frac{\hat\sigma_s(x)}{\sqrt n},\ \hat\theta_s(x)+\hat c_{1-\alpha}\frac{\hat\sigma_s(x)}{\sqrt n}\Bigr],\qquad (s,x)\in\Tc_0.
\end{equation*}

\begin{corollary}[Simultaneous confidence bands and tests] \label{cor:bands}
	Let Assumption~\ref{ass:sampling} hold, $p\in(0,1)$, Assumption~\ref{ass:nondeg} hold on $\Tc_0$, and $\alpha\in(0,1)$.
	\begin{enumerate}[(a)]
		\item $\pr\bigl(\theta_s(x)\in\hat{\mathcal{B}}_s(x)\text{ for all }(s,x)\in\Tc_0\bigr)\to1-\alpha$.
		\item The test that rejects $H_0:\theta_s(x)=0$ for all $(s,x)\in\Tc_0$ if $\max_{s\in\Sc_0}\sup_x\sqrt n|\hat\theta_s(x)|/\hat\sigma_s(x)>\hat c_{1-\alpha}$ has asymptotic level $\alpha$ and is consistent against every alternative.
		\item The set $\hat R=\{(s,x)\in\Tc_0:\sqrt n|\hat\theta_s(x)|>\hat c_{1-\alpha}\hat\sigma_s(x)\}$ satisfies $\liminf_{n\to\infty}\pr\bigl(\theta_s(x)\neq0\text{ for all }(s,x)\in\hat R\bigr)\ge1-\alpha$.
	\end{enumerate}
\end{corollary}

With $\Sc_0=\Spost$, Corollary~\ref{cor:bands}(a) provides uniform confidence bands for the dynamic FATT functions $\ATT_s$, $s\in\Spost$, and part (c) identifies the periods and the parts of the curve (e.g., the hours of the day) with a significant effect, with control of the familywise error rate. If Assumption~\ref{ass:nondeg} is in doubt, e.g., because all curves are pinned to a common value at some point, one may use the band of constant width obtained with $\hat\sigma_s\equiv1$, for which Corollary~\ref{cor:bands} holds under Assumption~\ref{ass:sampling} alone, provided that $\sigma_s(x)>0$ for at least one $(s,x)\in\Tc_0$. With $\Sc_0=\Spre$, part (b) is the functional version of the conventional pre-test of the hypothesis that there are no differences in pre-trends. As emphasized by \citet{roth2022pretest} and \citet{dette2024testing}, failure to reject this hypothesis is, however, no evidence in favor of parallel trends.

\subsection{Assessing functional parallel trends: equivalence tests} \label{sec:equivalence}

By Proposition~\ref{prop:identification}, the placebo coefficients $\theta_s$, $s\in\Spre$, are the deviations from parallel trends in the pre-treatment periods. The conventional pre-test checks whether $\theta_s\equiv0$ for all $s\in\Spre$, for instance with Corollary~\ref{cor:bands}(b). A non-rejection of this hypothesis may simply reflect low power, whereas in large samples economically negligible deviations lead to rejections \citep{roth2022pretest}. Following \citet{dette2024testing}, we therefore reverse the burden of proof and test whether the pre-treatment deviations are \emph{negligible}. Throughout this section, $t^*\ge2$ and $\Tpre=\Spre\times[0,1]$.

\noindent
We consider functional analogues of the maximum, the average and the root mean square (RMS) of the placebo effects in \citet{dette2024testing},
\begin{align*}
	d_\infty&=\max_{s\in\Spre}\sup_{x\in[0,1]}|\theta_s(x)|, \\ 
	d_{\mathrm{mean}}&=\frac{1}{|\Spre|}\sum_{s\in\Spre}\int_0^1w(x)\,\theta_s(x)\diff x, \\
	d_{\RMS}&=\Bigl(\frac{1}{|\Spre|}\sum_{s\in\Spre}\int_0^1\theta_s(x)^2\diff x\Bigr)^{1/2}, 
\end{align*}
where $w\ge0$ is a known continuous weight function with $\int_0^1w(x)\diff x=1$, e.g., $w\equiv1$ or a weight that is concentrated on the peak hours. We write $d_\RMS=\norm{\theta}_{2,\mathrm{pre}}$, where $\norm{f}^2_{2,\mathrm{pre}}=\langle f,f\rangle_{\mathrm{pre}}$ and $\langle f,g\rangle_{\mathrm{pre}}=|\Spre|^{-1}\sum_{s\in\Spre}\int_0^1f_s(x)g_s(x)\diff x$. For $w\equiv1$, $|d_{\mathrm{mean}}|\le d_\RMS\le d_\infty$. The maximum $d_\infty$ is the most demanding measure, as it is small only if the deviations are small in every pre-treatment period and at every point of the curve. The average $d_{\mathrm{mean}}$ is subject to cancellation if the deviations change their sign over time or along the curve, which the RMS avoids. In Remark~\ref{ex:quantile}, $d_{\mathrm{mean}}$ with $w\equiv1$ measures pre-trends in the (trimmed) means of the units' outcomes. If all quantile levels are used, which is possible for the RMS test (Remark~\ref{rem:fclt}(d)), $(\int_0^1\theta_s(x)^2\diff x)^{1/2}$ is the Wasserstein distance between the average distribution of the treated units in period $s$ and its prediction under parallel trends, provided the latter is a distribution. For thresholds $\delta,\tau,\zeta>0$, below which deviations are considered negligible, we test
\begin{align}
	&H_0^{\infty}:d_\infty\ge\delta &&\text{vs.}&& H_1^{\infty}:d_\infty<\delta, \label{eq:H_infty}\\
	&H_0^{\mathrm{mean}}:|d_{\mathrm{mean}}|\ge\tau &&\text{vs.}&& H_1^{\mathrm{mean}}:|d_{\mathrm{mean}}|<\tau, \notag \\ 
	&H_0^{\RMS}:d_\RMS\ge\zeta &&\text{vs.}&& H_1^{\RMS}:d_\RMS<\zeta. \notag 
\end{align}
A rejection of $H^\infty_0$ at level $\alpha$ means that, with confidence $1-\alpha$, the trends of the treatment and the control group deviate by less than $\delta$ in every pre-treatment period and at every point of the curve. The thresholds are measured in the units of the outcome, and their choice has to reflect the application (see \citet{dette2024testing} for a discussion and Remark~\ref{rem:threshold} for reporting the smallest threshold for which equivalence can be established).

\noindent
We test these hypotheses as follows. Let $\alpha\in(0,1/2)$, and let $z_{1-\alpha}$ denote the $(1-\alpha)$-quantile of the standard normal distribution. Except for the bootstrap-based (T2), each of the following tests rejects the null hypothesis if an asymptotic upper confidence bound for the respective measure of pre-trend violations is smaller than the threshold.
\begin{enumerate}[(T1)]
	\item \emph{Intersection-union test for $H^\infty_0$.} Reject $H^\infty_0$ if
	\begin{equation}\label{eq:test_IU}
			\hat U_\infty=\max_{(s,x)\in\Tpre}\Bigl\{|\hat\theta_s(x)|+z_{1-\alpha}\frac{\hat\sigma_s(x)}{\sqrt n}\Bigr\}<\delta.
	\end{equation}
	\item \emph{Bootstrap test for $H^\infty_0$.} Let $\hat d_\infty=\norm{\hat\theta}_{\Tpre}$ and define the constrained estimator $\hat\theta^{\mathrm{c}}=(\delta/\hat d_\infty)\,\hat\theta$, which satisfies $\norm{\hat\theta^{\mathrm{c}}}_{\Tpre}=\delta$ and thus lies on the boundary of $H^\infty_0$. With $\hat\theta^{*(b)}$ from Algorithm~\ref{alg:multiplier}, compute $\hat d^{*(b)}_\infty=\bigl\|\hat\theta^{\mathrm{c}}+\hat\theta^{*(b)}\bigr\|_{\Tpre}$, for $b=1,\dots,B$, let $\hat q^*_\alpha$ denote their empirical $\alpha$-quantile, and reject $H^\infty_0$ if
	$\hat d_\infty<\hat q^*_\alpha$.
	
	\item \emph{Test for $H^{\mathrm{mean}}_0$.} Let $L_w(f)=|\Spre|^{-1}\sum_{s\in\Spre}\int_0^1w(x)f_s(x)\diff x$, $\hat d_{\mathrm{mean}}=L_w(\hat\theta)$ and $\hat\sigma^2_{\mathrm{mean}}=n^{-1}\sum_{i=1}^nL_w(\hat\psi_i)^2$. Reject $H^{\mathrm{mean}}_0$ if $\hat U_{\mathrm{mean}}=|\hat d_{\mathrm{mean}}|+z_{1-\alpha}\hat{\sigma}_{\mathrm{mean}}/\sqrt{n}<\tau$.
	\item \emph{Test for $H^\RMS_0$.} Let $\hat d^2_\RMS=\norm{\hat\theta}^2_{2,\mathrm{pre}}$ and $\hat\sigma^2_\RMS=4n^{-1}\sum_{i=1}^n\langle\hat\theta,\hat\psi_i\rangle^2_{\mathrm{pre}}$. Reject $H^\RMS_0$ if
	\begin{equation}\label{eq:test_rms}
		\hat U_\RMS=\Bigl(\hat d^2_\RMS+z_{1-\alpha}\frac{\hat\sigma_\RMS}{\sqrt n}\Bigr)^{1/2}<\zeta.
	\end{equation}
\end{enumerate}

The four tests are functional versions of the tests of \citet[Section~4.2]{dette2024testing}. (T1) and (T3) correspond to their tests for the maximum and the mean of the placebo coefficients, (T2) to their constrained bootstrap test in the cluster-robust version of their Remark~4.1(a), and (T4) to their test for the RMS. Indeed, $\hat\theta^{\mathrm{c}}+\hat\theta^{*(b)}$ is the event-study estimator computed from bootstrap data that are generated under the constraint, $\Delta^*_i=\hat\mu^{\mathrm{c}}_{G_i}+\xi_i^{(b)}(\Delta_i-\bar\Delta_{G_i})$ with $\hat\mu^{\mathrm{c}}_1-\hat\mu^{\mathrm{c}}_0=\hat\theta^{\mathrm{c}}$. The two differences in the implementation, standard normal instead of folded normal quantiles in (T1) and (T3) and a variance estimator instead of self-normalization in (T4), do not affect the asymptotic properties (see Remark~\ref{rem:variants}(c) in the supplementary material).
	
The test (T1) rejects if and only if, at every point $(s,x)\in\Tpre$, the one-sided test of the pointwise hypothesis $|\theta_s(x)|\ge\delta$, that rejects if $|\hat\theta_s(x)|+z_{1-\alpha}\hat\sigma_s(x)/\sqrt n<\delta$, rejects. Since $H^\infty_0$ is the \emph{union} of these pointwise hypotheses, (T1) is an intersection-union test, which has asymptotic level $\alpha$ without any adjustment for the number of points \citep{berger1996bioequivalence}. A false rejection of $H^\infty_0$ requires a false rejection at a point where the pointwise hypothesis holds. In particular, the critical value does not involve the distribution of a supremum over $\Tpre$. The price is that (T1) is conservative if the maximal deviation is attained on a large set. The bootstrap test (T2) takes the dependence along the curve into account and can be less conservative in this case. The tests (T3) and (T4) are based on the expansions $\sqrt n(\hat d_{\mathrm{mean}}-d_{\mathrm{mean}})=L_w(\sqrt n(\hat\theta-\theta))$ and $\sqrt n(\hat d^2_\RMS-d^2_\RMS)=2\langle\theta,\sqrt n(\hat\theta-\theta)\rangle_{\mathrm{pre}}+O_\pr(n^{-1/2})$, whose asymptotic variances are estimated with the influence functions.

\begin{theorem}[Validity of the equivalence tests] \label{thm:equivalence}
		Let Assumption~\ref{ass:sampling} hold, $p\in(0,1)$, $t^*\ge2$ and $\alpha\in(0,1/2)$, and let ``reject'' refer to the respective test. Let $\Ec=\{(s,x)\in\Tpre:|\theta_s(x)|=d_\infty\}$ denote the set of points at which the deviation from parallel trends is maximal.
		\begin{enumerate}[(a)]
			\item (IU test) If Assumption~\ref{ass:nondeg} holds on $\Tpre$, then $\limsup_{n\to\infty}\pr(\text{reject})\le\alpha$ under $H^\infty_0$, and $\pr(\text{reject})\to\alpha$ if $d_\infty=\delta$ and $\Ec$ consists of a single point. Under $H^\infty_1$, $\pr(\text{reject})\to1$.
			\item (Bootstrap test) $\pr(\text{reject})\to0$ if $d_\infty>\delta$, and $\pr(\text{reject})\to1$ if $d_\infty<\delta$. If $d_\infty=\delta$ and Assumption~\ref{ass:nondeg} holds on $\Tpre$, then $\limsup_{n\to\infty}\pr(\text{reject})\le\alpha$, and $\pr(\text{reject})\to\alpha$ if $\Ec$ consists of a single point.
			\item (Mean test) $\pr(\text{reject})\to0$ if $|d_{\mathrm{mean}}|>\tau$, and $\pr(\text{reject})\to1$ if $|d_{\mathrm{mean}}|<\tau$. If $|d_{\mathrm{mean}}|=\tau$ and $\sigma^2_{\mathrm{mean}}=\ex[L_w(\psi_i)^2]>0$, then $\pr(\text{reject})\to\alpha$.
			\item (RMS test) $\pr(\text{reject})\to0$ if $d_\RMS>\zeta$, and $\pr(\text{reject})\to1$ if $d_\RMS<\zeta$. If $d_\RMS=\zeta$ and $\sigma^2_\RMS=4\,\ex[\langle\theta,\psi_i\rangle_{\mathrm{pre}}^2]>0$, then $\pr(\text{reject})\to\alpha$. For this part, Assumption~\ref{ass:sampling}(ii) can be replaced by $\ex[\int_0^1Y_{i,t}(x)^2\diff x]<\infty$, $t=1,\dots,T$.
		\end{enumerate}
\end{theorem}

Parts (a) and (b) correspond to Theorem~4.1 of \citet{dette2024testing}. In contrast to the scalar case with several placebo coefficients of equal size, where the intersection-union test is very conservative, both (T1) and (T2) are asymptotically exact at the boundary of the null hypothesis if the maximal deviation is attained at a single point, which is the typical situation for curves. They are conservative if the maximal deviation is attained on a larger set, e.g., if the deviation is constant along the curve; in this case, the measures $d_{\mathrm{mean}}$ and $d_\RMS$ are more informative.

\begin{remark}[Smallest equivalence thresholds] \label{rem:threshold}
	If no threshold can be justified a priori, \citet{dette2024testing} recommend reporting the smallest threshold for which the null hypothesis can be rejected. For (T1), (T3) and (T4), these are the upper confidence bounds $\hat U_\infty$, $\hat U_{\mathrm{mean}}$ and $\hat U_\RMS$ themselves. By Theorem~\ref{thm:equivalence}, applied with the threshold equal to the true value of the respective measure, they are asymptotic upper confidence bounds with level (at least) $1-\alpha$ for $d_\infty$, $|d_{\mathrm{mean}}|$ and $d_\RMS$; for instance, $\liminf_{n\to\infty}\pr(d_\infty\le\hat U_\infty)\ge1-\alpha$ under Assumption~\ref{ass:nondeg} on $\Tpre$. For (T2), the smallest threshold $\delta^*_{\mathrm{B}}=\inf\{\delta>0:\hat d_\infty<\hat q^*_\alpha(\delta)\}$, where $\hat q^*_\alpha(\delta)$ denotes the bootstrap quantile in (T2) for the threshold $\delta$, is computed by a one-dimensional search, and the same applies to the folded normal versions of (T1) and (T3) in Remark~\ref{rem:variants}(c) in the supplementary material, as $\Qc_{\NF(\delta,v)}(\alpha)$ is increasing in $\delta$. As suggested by \citet{dette2024testing}, the smallest thresholds can be compared with the magnitude of the estimated treatment effects. For example, if $\hat U_\infty$ exceeds $\max_{s\in\Spost}\norm{\hat\theta_s}_\infty$, the estimated effects could be produced by a violation of parallel trends of a size that is not excluded by the pre-treatment data.
\end{remark}

\subsection{Discretely observed and noisy curves} \label{sec:discrete}

In practice, the curves are recorded on a grid, possibly with measurement error. We assume that the outcomes are observed at the equidistant points $x_j=j/d$, $j=1,\dots,d$. The procedures below are defined for a given grid and a given bandwidth $h$ of the smoother. In the asymptotic analysis (Theorem~\ref{thm:smoothing}), the number of grid points $d=d_n$ and the bandwidth $h=h_n$ depend on $n$, which is needed for inference on $\theta$ itself. Remark~\ref{rem:smoothing}(d) explains what holds for fixed $d$ and $h$.

\begin{assumption}[Measurement] \label{ass:measurement}
	We observe $Z_{i,t,j}=Y_{i,t}(x_j)+e_{i,t,j}$, $i=1,\dots,n$, $t=1,\dots,T$, $j=1,\dots,d$, where
	\begin{enumerate}[(i)]
		\item For every $n$, the vectors $(Y_{i,1},\dots,Y_{i,T},G_i,e_i)$, $i=1,\dots,n$, with $e_i=(e_{i,t,j})_{t\le T,\,j\le d}$, are independent and identically distributed, and the latent curves satisfy Assumption~\ref{ass:sampling}.
		\item $\ex[e_{i,t,j}\mid G_i]=0$ for all $t$, $j$ and $i$.
		\item There are constants $r\ge2$ and $C_e<\infty$, which do not depend on $n$, such that
		\[
		\ex\Bigl[\Bigl|\sum_{j=1}^da_je_{i,t,j}\Bigr|^r\Bigr]\le C_e\Bigl(\sum_{j=1}^da_j^2\Bigr)^{r/2}\qquad\text{for all }a\in\R^d\text{ and }t=1,\dots,T.
		\]
	\end{enumerate}
\end{assumption}

Assumption~\ref{ass:measurement} allows for arbitrary dependence of the measurement errors over the periods, for dependence between the errors and the latent curves (e.g., errors whose variance depends on the level of the curve), and for heteroscedasticity and dependence along the grid. Condition (iii) restricts the dependence along the grid. It holds, for instance, if, for every $t$, the errors $e_{i,t,1},\dots,e_{i,t,d}$ are independent with uniformly bounded moments of order $r$, by Rosenthal's inequality \citep{rosenthal1970subspaces}; if they are $m$-dependent with uniformly bounded moments of order $r$, by splitting the sum into $m+1$ sums of independent variables; or if they form a linear process $e_{i,t,j}=\sum_{k\in\Z}b_k\eta_{i,t,j-k}$ with $\sum_k|b_k|<\infty$ and i.i.d.\ innovations with $\ex[|\eta_{i,t,j}|^r]<\infty$. More generally, it suffices that, for every $t$, the errors along the grid form a possibly nonlinear Bernoulli shift $e_{i,t,j}=g_{t,j}(\dots,\eta_{i,t,j-1},\eta_{i,t,j})$ with i.i.d.\ innovations whose physical dependence measures in $L^r$ are summable uniformly in $j$ and $d$. This includes heteroscedastic and locally stationary errors, e.g., with $g_{t,j}=g_t(j/d,\cdot)$ \citep{zhou2009local,dahlhaus2019towards}, and follows from the martingale decomposition and Burkholder's inequality, as in the proof of Lemma~1 of \citet{liu2010asymptotics} for stationary processes. Condition (iii) also holds under suitable $\alpha$- or $\beta$-mixing conditions (see \citet{hill2025mixingale} and \citet{heinrichs2026note} for the relationship between mixing and physical dependence). For $r=2$, (iii) states that the covariance matrices of $(e_{i,t,1},\dots,e_{i,t,d})$ have uniformly bounded spectral norms.

\noindent
Let $K$ be a symmetric, non-negative and Lipschitz continuous kernel with support $[-1,1]$ and $\int_{-1}^1K(u)\diff u=1$, let $h>0$ be a bandwidth, and let
\[
w_j(x)=\frac{K((x_j-x)/h)}{\sum_{k=1}^dK((x_k-x)/h)},\qquad (S_hf)(x)=\sum_{j=1}^dw_j(x)f(x_j),\qquad x\in[0,1],
\]
denote the Nadaraya-Watson weights and smoother. The weights are well-defined if $h\le1/2$ and $dh\ge c_K$, where $c_K$ only depends on $K$ (Lemma~\ref{lem:smoothing} in Supplement \ref{sec:proof}). We smooth each curve, $\tilde Y_{i,t}(x)=\sum_{j=1}^dw_j(x)Z_{i,t,j}$, and compute the estimator $\tilde\theta$, the influence functions $\tilde\psi_i$, the standard errors $\tilde\sigma_s$, the bootstrap of Algorithm~\ref{alg:multiplier} and the tests of Section~\ref{sec:equivalence} from the smoothed curves $\tilde Y_{i,t}$ instead of $Y_{i,t}$. Since the smoother is linear and the grid is common to all curves, the order of smoothing and estimation does not matter: $\tilde\theta_s=S_h\hat\theta^Z_s$, where $\hat\theta^Z_s$ is the event-study estimator (equivalently, by Proposition~\ref{prop:twfe}, the TWFE estimator) computed from the raw data on the grid.

\begin{theorem}[Smoothed curves] \label{thm:smoothing}
	Let Assumption~\ref{ass:measurement} hold and $p\in(0,1)$, and let $d=d_n$ and $h=h_n$ satisfy $h_n\to0$ and $d_nh_n^{1+2/r}\to\infty$ as $n\to\infty$. Let $[a,b]\subseteq[0,1]$ be such that
	\begin{equation}\label{eq:bias}
		\sqrt n\max_{s\in\Sc}\sup_{x\in[a,b]}\bigl|(S_h\theta_s)(x)-\theta_s(x)\bigr|\to0.
	\end{equation}
	Then the conclusions of Theorems~\ref{thm:fclt} and~\ref{thm:bootstrap} hold for $\tilde\theta$, $\tilde\sigma$ and the bootstrap computed from the smoothed curves, with $\Tc$ replaced by $\Sc\times[a,b]$. Consequently, Corollaries~\ref{cor:functionals} and~\ref{cor:bands} and Theorem~\ref{thm:equivalence} remain valid with $[0,1]$ replaced by $[a,b]$. 
\end{theorem}
\begin{remark} \label{rem:smoothing}
	\begin{enumerate}[(a)]
		\item \emph{Bias.} The smoothing bias always vanishes. Under Assumption~\ref{ass:sampling}, the functions $\theta_s$ are H\"older continuous with exponent $\gamma$, and $\norm{S_h\theta_s-\theta_s}_\infty=O(h^\gamma)$ uniformly on $[0,1]$, including the boundary (Lemma~\ref{lem:smoothing}(a) in Supplement \ref{sec:proof}). Condition~\eqref{eq:bias} only concerns the \emph{rate} of the bias relative to $n^{-1/2}$. If the functions $\theta_s$ are smoother, the bias is of order $h^2+d^{-1}$ in the interior of $[0,1]$, but only of order $h$ within distance $h$ of the boundary, where the Nadaraya-Watson weights are not centered at $x$. Hence, the faster rate in (ii) requires $[a,b]\subset(0,1)$. Local linear weights remove this boundary effect. Moreover, \eqref{eq:bias} only has to hold for the coefficients that enter the respective procedure, and it holds trivially if $\theta_s\equiv0$, e.g., for the placebo coefficients under parallel trends and for the post-treatment coefficients under the null hypothesis of no effect.
		\item 		 \emph{Sufficient conditions.} Condition~\eqref{eq:bias} holds
		\begin{enumerate}[(i)]
			\item with $[a,b]=[0,1]$ if $\sqrt n\,h_n^\gamma\to0$, where $\gamma$ is the H\"older exponent in Assumption~\ref{ass:sampling}(ii);
			\item for every $[a,b]\subset(0,1)$ if the functions $\theta_s$, $s\in\Sc$, are differentiable with Lipschitz continuous derivatives and $\sqrt n(h_n^2+d_n^{-1})\to0$.
		\end{enumerate}
		Specifically, (i) follows from Lemma~\ref{lem:smoothing}(a) in Supplement \ref{sec:proof}, because $\theta_s$ is H\"older continuous with exponent $\gamma$ and constant at most $2(\ex[M_i\mid G_i=1]+\ex[M_i\mid G_i=0])$ by Assumption~\ref{ass:sampling}(ii), and (ii) follows from Lemma~\ref{lem:smoothing}(b) in Supplement \ref{sec:proof}, because $[a,b]\subseteq[h,1-h]$ for all sufficiently large $n$.
		\item \emph{Noise.} The condition $dh^{1+2/r}\to\infty$ ensures that the measurement errors are negligible. It does not involve $n$, because the averaging over the units reduces the measurement errors at the same rate as the sampling variability of the curves. In particular, one need not reconstruct each curve with uniform error $o_{\pr}(n^{-1/2})$, as required by \citet{nie2026semiparametric}.  Hence, the grid only has to be fine enough to make the bias negligible, e.g., $d\gg\sqrt n$ in case (ii). No smoothness of the individual curves beyond Assumption~\ref{ass:sampling}(ii) is required. This is in line with the FDA literature on dense functional data, where presmoothing is asymptotically negligible for inference on mean functions \citep{zhang2007statistical,degras2011simultaneous}.
		\item \emph{Fixed grid and bandwidth.} The asymptotic framework with $d\to\infty$ and $h\to0$ is only needed for inference on $\theta$ itself. For fixed $d$ and $h$ such that the weights are well-defined, the smoothed curves $\tilde Y_{i,t}$ are Lipschitz continuous with a square-integrable random Lipschitz constant, so that they satisfy Assumption~\ref{ass:sampling} with $\gamma=1$, and $\ex[\tilde Y_{i,s}-\tilde Y_{i,t^*}\mid G_i=g]=S_h\mu_{g,s}$ by Assumption~\ref{ass:measurement}(ii). Hence, all results of Sections~\ref{sec:asymptotics}-\ref{sec:equivalence} apply to the smoothed curves, with $\theta$ replaced by $S_h\theta$. The measurement errors then only increase the variance, which is captured by $\tilde\sigma$ and the bootstrap. In particular, tests of the hypotheses $\theta_s\equiv0$ (no effect, conventional pre-test) are valid for any fixed grid and bandwidth. For the equivalence tests, in contrast, the bias matters. As $\norm{S_h\theta_s}_\infty\le\norm{\theta_s}_\infty$, smoothing flattens peaks, which makes (T1) and (T2) anti-conservative if the bias is not negligible. Hence, the bandwidth should be small relative to the features of $\theta_s$ (undersmoothing). A small bandwidth only increases the variance, which is accounted for by $\tilde\sigma$ and the bootstrap.
		\item \emph{No smoothing.} If the curves are observed without measurement error, one may skip the smoothing and compute all procedures on the grid. By the asymptotic equicontinuity implied by Theorem~\ref{thm:fclt}, suprema over grids with mesh tending to zero have the same limits as the corresponding suprema over $[0,1]$. With measurement errors, smoothing is not needed for pointwise inference, but it is needed for simultaneous inference over a fine grid. Without smoothing, the measurement errors contribute a non-vanishing and only weakly dependent component at every grid point, so that the suprema in Section~\ref{sec:bootstrap} grow with $d$ like maxima of independent normal variables, i.e., at the rate $\sqrt{2\log d}$.
	\end{enumerate}
\end{remark}

\section{Simulations} \label{sec:simulations}

We evaluate the finite-sample performance of the functional event-study estimator, the simultaneous confidence bands of Section~\ref{sec:bootstrap}, and the pre-trend equivalence tests of Section~\ref{sec:equivalence} in a Monte Carlo experiment modeled on a panel of daily load curves (e.g., hourly electricity consumption of households before and after a time-of-use tariff).

\subsection{Data generating process} \label{sec:sim_dgp}

We consider a balanced panel of $n\in\{100,200,500,1000,2000\}$ units observed over $T=6$ periods on an equidistant grid $x_j=j/d$, $j=1,\dots,d$, with $d=96$, corresponding to quarter-hourly recordings over a day. The last pre-treatment period is $t^*=3$, so that $\Spre=\{1,2\}$, $\Spost=\{4,5,6\}$, and $|\Sc|=5$. Treatment is assigned independently as $G_i\sim\mathrm{Bernoulli}(0.5)$. All integrals over $[0,1]$ are Riemann sums on the grid, and all suprema are maxima over the grid points. The latent curves follow the two-way model
\begin{equation}\label{eq:sim_dgp}
	Y_{i,t}(x)=\alpha_i(x)+\lambda_t(x)+G_i\,b_t(x)+G_i\,\id(t>t^*)\,\ATT_t(x)+\eta_{i,t}(x),
\end{equation}
for $x\in[0,1],\ t=1,\dots,T, i=1, \dots, n$. We allow the mean of the fixed effect $\alpha_i$ to depend on $G_i$ while the time effect $\lambda_t$ is a common deterministic shock. For $t\in\Spost$, the functional ATT $\ATT_t$ is chosen such that it corresponds to an evening reduction in electricity demand that phases in over post-treatment periods (see Supplement~\ref{sec:sim_appendix} for details). The curves $b_t$ govern pre-trend deviations, with $b_{t^*}\equiv0$ and $b_t\equiv0$ on $\Spost$. On $\Spre$, we consider exact parallel trends ($b_s\equiv0$), a spike (a localized bump of height $c$ at mid-day in period~$1$, halved in period~$2$, so $d_\infty=c$ is attained at a single point and $|\Ec|=1$), and a flat violation ($b_1\equiv b_2\equiv c$, so $d_\infty=|d_{\mathrm{mean}}|=d_\RMS=c$ and $\Ec=\Tpre$).
An intermediate ridge violation is reported in the supplement. The model errors $\eta_{i,t}$ are smooth Gaussian processes on $[0,1]$, AR(1) across periods and correlated along the day. These choices are in line with Assumptions~\ref{ass:sampling} and~\ref{ass:nondeg}. For the experiments that correspond to Section~\ref{sec:discrete}, the curves are observed on the grid with additive measurement error and then smoothed by Nadaraya-Watson. Exact functional forms, baseline parameter values, and further simulation results (ridge power curves, $\delta$ and $\sigma_\eta$ sensitivity, bandwidth variation, panel length, grid density, treatment share, and test variants) are collected in the supplement.

\subsection{Implementation} \label{sec:sim_methods}

All procedures are evaluated at nominal level $\alpha=0.05$ across $R=2000$ Monte Carlo replications, with $B=999$ Gaussian multiplier draws per replication. In each replication, we compute the DiD contrasts, influence functions, pointwise standard errors and simultaneous bands for $(\theta_s)_{s\in\Spost}$ as in Corollary~\ref{cor:bands}. The naive pointwise band uses the critical value $z_{1-\alpha/2}\approx1.96$. 
On $\Spre$ we set $\delta=\tau=\zeta=0.25$ and $w\equiv1$, and vary the height of the pre-trend deviation in the spike and flat designs $c\in[0,0.40]$ including the boundary $c=0.25$. 

\subsection{Results} \label{sec:sim_results}

Table~\ref{tab:sim_exact} summarizes band coverage and equivalence tests under exact parallel trends ($c=0$) in the design without measurement error where no smoothing is required. The impact of smoothing is shown in Supplement Table~\ref{tab:sim_noisy}.
The simultaneous bands (sim) attain approximately nominal $95\%$ coverage at all sample sizes considered, whereas the pointwise bands (pt) cover the true post-treatment curve in only about $43\%$ to $49\%$ of replications.
The mean bootstrap critical value for the simultaneous bands is about $3.06$ across the sample sizes in Table~\ref{tab:sim_exact} (versus the pointwise value $1.96$).
The joint pre-test of $H_0:\theta\equiv0$ on $\Spre$ has size close to $\alpha$.
Among the equivalence tests at $\delta=\tau=\zeta=0.25$, the mean and RMS tests (T3, T4)  have high power for small and moderately large panels, respectively. 
The intersection-union test (T1) is weak in moderate samples (rejection rate $0$ at $n\le200$ and $0.22$ at $n=500$) but rises to $0.90$ at $n=1000$ and $1$ at $n=2000$.
The constrained bootstrap (T2) is intermediate.
 
\begin{table}[H]
	\centering
	\caption{Exact parallel trends ($c=0$), no measurement error, $\delta=\tau=\zeta=0.25$. Monte Carlo rejection/coverage rates over $R=2000$ replications with $B=999$.}
	\label{tab:sim_exact}
	\begin{tabular}{rrrrrrrr}
		\toprule
		$n$ & Cov.\ (sim) & Cov.\ (pt) & Pre-test & T1 & T2 & T3 & T4 \\
		\midrule
		100  & 0.940 & 0.440 & 0.060 & 0.000 & 0.196 & 0.989 & 0.433 \\
		200  & 0.928 & 0.434 & 0.059 & 0.000 & 0.367 & 1.000 & 0.873 \\
		500  & 0.951 & 0.475 & 0.053 & 0.222 & 0.732 & 1.000 & 1.000 \\
		1000 & 0.940 & 0.486 & 0.045 & 0.899 & 0.963 & 1.000 & 1.000 \\
		2000 & 0.959 & 0.490 & 0.048 & 1.000 & 1.000 & 1.000 & 1.000 \\
		\bottomrule
	\end{tabular}
\end{table}

Table~\ref{tab:sim_boundary_main} reports rejection rates at the equivalence boundary $c=\delta=\tau=\zeta=0.25$ for the spike and flat designs at $n=500$, $1000$ and $2000$.
Under the spike, T1 approaches $\alpha$ from below ($0.001$, $0.040$, $0.050$), while T2 approaches from above ($0.216$, $0.137$, $0.068$).
Under the flat design, T1 and T2 stay near zero, T3 stays near $\alpha$ ($0.053$, $0.050$, $0.052$), and T4 is slightly conservative.
The T1 and T2 contrast matches the extremal-set prediction of Theorem~\ref{thm:equivalence}.
Because T1 rejects if and only if $\hat U_\infty<\delta$, the boundary T1 rates are also the finite-sample non-coverage rates of $\hat U_\infty$ for $d_\infty$. In practice, for the sup-norm tests, one should treat T1 (or, equivalently, $\hat U_\infty$) as the default procedure and T2 as a complement that is less conservative, but that can be liberal at localized boundaries in moderate samples. 

\begin{table}[ht]
	\centering
	\caption{Rejection rates at $c=\delta=\tau=\zeta=0.25$ with no measurement error ($R=2000$, $B=999$, $\alpha=0.05$). Bold entries lie on the boundary of that test's null (T1 and T2 in every row; T3 and T4 only under Flat).}
	\label{tab:sim_boundary_main}
	\begin{tabular}{lrrrrrr}
		\toprule
		Design & $n$ & T1 & T2 & T3 & T4 & Pre-test \\
		\midrule
		Spike & 500  & \textbf{0.001} & \textbf{0.216} & 1.000 & 0.998 & 0.514 \\
		Spike & 1000 & \textbf{0.040} & \textbf{0.137} & 1.000 & 1.000 & 0.885 \\
		Spike & 2000 & \textbf{0.050} & \textbf{0.068} & 1.000 & 1.000 & 0.999 \\
		Flat  & 500  & \textbf{0.000} & \textbf{0.002} & \textbf{0.053} & \textbf{0.023} & 1.000 \\
		Flat  & 1000 & \textbf{0.000} & \textbf{0.002} & \textbf{0.050} & \textbf{0.031} & 1.000 \\
		Flat  & 2000 & \textbf{0.000} & \textbf{0.002} & \textbf{0.052} & \textbf{0.042} & 1.000 \\
		\bottomrule
	\end{tabular}
\end{table}

\begin{figure}[H]
	\centering
	\includegraphics[width=\textwidth]{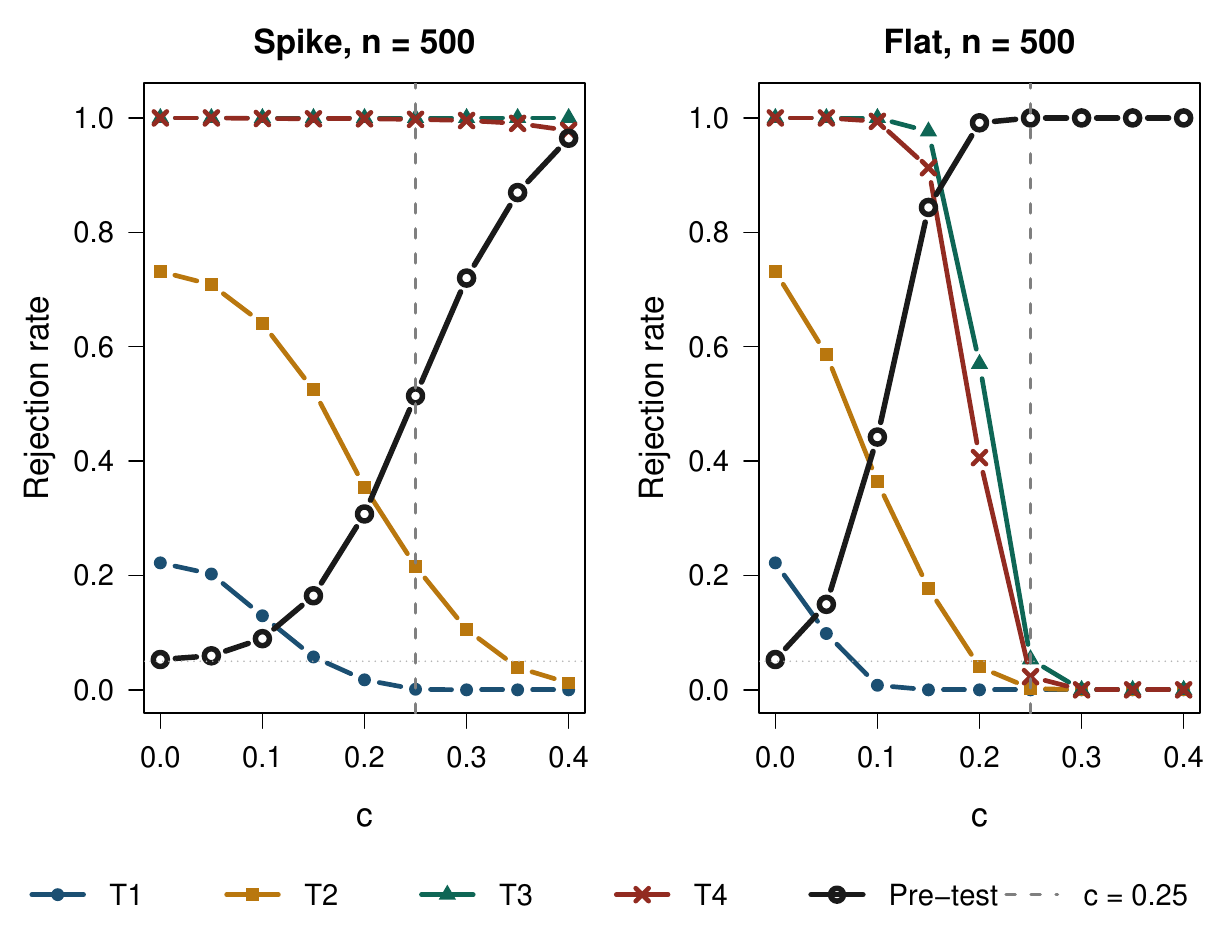}
	\caption{Equivalence and joint pre-test rejection rates versus the height~$c$ of the pre-trend deviation at $n=500$ ($\delta=\tau=\zeta=0.25$). The horizontal dotted line is the nominal level $\alpha=0.05$. Left: spike. Right: flat. The dashed vertical line is the null boundary $c=\delta$ for T1 and T2 and for T3 and T4 in the flat panel. Pre-test refers to a test of $H_0:\theta\equiv0$ on $\Spre$.}
	\label{fig:sim_power}
\end{figure}

Figure~\ref{fig:sim_power} reports rejection rates as functions of the pre-trend scale~$c$ for the spike and flat designs at $n=500$. The vertical line marks the equivalence boundary $c=\delta=0.25$. Under the spike, T3 and T4 remain powerful across the grid because a single, local deviation in pre-trends barely moves the mean or RMS. Near the spike boundary, T2 retains more power than T1, but that gain comes with the size distortion noted above. T1 stays conservative. Under the flat violation, T1 and T2 almost never reject for $c\ge0.2$, as predicted when the extremal set is large, whereas T3 has approximately correct size at $c=\delta$ (rejection rate $0.053$) and T4 is slightly conservative ($0.023$). The joint pre-test has low power against spikes near the boundary ($0.51$ at $c=\delta$) but power one against flat alternatives of the same height.

\section{Empirical illustration: London ToU load curves} \label{sec:empirical}

We illustrate the procedures with household half-hourly load curves from the public Low Carbon London smart-meter extract \citep{london_datastore}. The treated group comprises households on a dynamic time-of-use (ToU) tariff during calendar 2013, whereas the control group comprises standard flat-rate (Std) households. The data set is a balanced monthly panel from July~2012 to December~2013 ($n=4207$, of which $n_1=853$ ToU and $n_0=3354$ Std). We take $t^*=\text{December }2012$ as the reference month, and set $\Spre=\{2012\text{-}07,\ldots,2012\text{-}11\}$ and $\Spost=\{2013\text{-}01,\ldots,2013\text{-}12\}$. The outcome $Y_{i,t}$ is the household's mean kWh consumption in each of the $d=48$ half-hour-of-day slots in month~$t$. Inference uses $B=999$ and $\alpha=0.05$.

\begin{figure}[H]
	\centering
	\includegraphics[width=\textwidth]{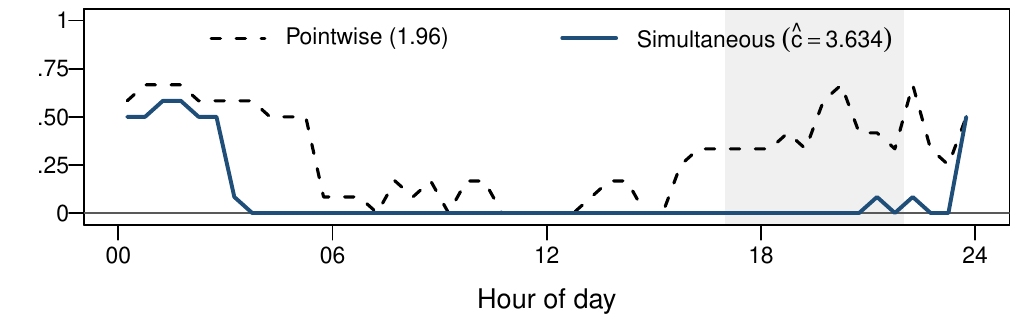}
	\caption{Share of the twelve post-treatment months whose $95\%$ band excludes zero, by hour of day. Dashed: pointwise critical value $1.96$. Solid: simultaneous critical value $\hat c=3.634$. Gray shade: 17:00 to 22:00.}
	\label{fig:lcl_excl}
\end{figure}

On $\Spre$, $\hat d_\infty=0.0332$, $\hat d_{\mathrm{mean}}=0.0047$ and $\hat d_\RMS=0.0106$ (kWh per half-hour). The smallest equivalence thresholds, which are largely driven by the overnight hours, are $\hat U_\infty=0.0438$, $\delta_{\mathrm{B}}^*=0.0427$, $\hat U_{\mathrm{mean}}=0.0113$ and $\hat U_\RMS=0.0134$. If attention is restricted to the peak hours 17:00 to 22:00, the pre-treatment supremum falls to $0.0109$ and the T1 threshold to about $0.021$.  
On $\Spost$, the simultaneous critical value is $\hat c=3.634$ (versus the pointwise $1.96$). Figure~\ref{fig:lcl_excl} shows, for each half-hour, the share of the twelve post months whose $95\%$ band excludes zero. As expected, simultaneous bands exclude zero less often than pointwise bands. The gap is sharpest in the peak evening window from 17:00 to 22:00. There, the DiD estimates are negative, so pointwise exclusions are in the direction the ToU tariff targets (lower peak load), but they become insignificant once the honest simultaneous bands are used. Simultaneous bands cover zero in about $91.8\%$ of post-treatment month-by-slot cells ($99.2\%$ in that evening window). The largest absolute post-treatment DiD estimate on the grid is $0.0371$, which is of the same order as the pre-treatment $\hat d_\infty$. Consequently, the simultaneous bands fail to reject zero in 91.8\% of post-treatment cells (99.2\% in the evening window), while the remaining significant effects may, to a large extent, be driven by deviations from parallel trends. 

\section{Conclusion} \label{sec:conclusion}

This paper develops difference-in-differences methods for panels of curves. Under pointwise parallel trends, the functional ATT is identified by the usual event-study contrasts, and the estimator coincides with the TWFE regression run along the curve. We develop  a function-valued central limit theorem with multiplier-bootstrap simultaneous bands, functional equivalence tests for pre-trends in the supremum, mean and RMS norms, and validity under discrete noisy observation after smoothing. Simulations confirm near-nominal band coverage and clarify when the different equivalence tests have power. We further provide an empirical illustration where we incorporate uncertainty about parallel trends through smallest equivalence thresholds and uncertainty about sampling variation through simultaneous confidence bands. In this application, effects that are significant with pointwise inference while assuming exactly parallel trends turn largely insignificant.
 
\clearpage
\section*{Funding}
No funding was received for this research.

\section*{Disclosure statement}
The authors report there are no competing interests to declare.

\section*{Disclosure of generative AI use}
Generative AI tools were used for proofreading, \LaTeX\ formatting, coding assistance, limited revision of manuscript prose, and double-checking mathematical proofs. The authors reviewed and take full responsibility for all content, and any remaining errors are theirs.

\section*{Data availability statement}
The data that support the findings of this study are openly available. The Low Carbon London smart-meter dataset is available from the London Datastore \citep{london_datastore}, and the minimum-wage dataset used in the supplement is available from the replication archive of \citet{cengiz2019}.

\bibliography{bibliography}

\clearpage
\section*{Supplement}
\setcounter{section}{0}
\setcounter{subsection}{0}
\setcounter{table}{0}
\setcounter{figure}{0}
\setcounter{equation}{0}
\setcounter{theorem}{20}
\renewcommand{\thesection}{S\arabic{section}}
\renewcommand{\thetable}{S\arabic{table}}
\renewcommand{\thefigure}{S\arabic{figure}}
\renewcommand{\theequation}{S\arabic{equation}}
\makeatletter
\renewcommand{\theHsection}{S.\arabic{section}}
\renewcommand{\theHsubsection}{S.\arabic{section}.\arabic{subsection}}
\renewcommand{\theHtable}{S.\arabic{table}}
\renewcommand{\theHfigure}{S.\arabic{figure}}
\renewcommand{\theHequation}{S.\arabic{equation}}
\makeatother
\section{Staggered treatment assignment and simultaneous bands} \label{sec:emp_cengiz}

As indicated in Remark~\ref{rem:staggered}, we apply our method to a staggered design. 
The data are taken from the replication archive of \citet{cengiz2019}, who study the effect of state minimum-wage increases on low-wage employment across the wage distribution. The individual units are U.S.\ states. 
A cohort is all states with a binding state (not federal) minimum-wage increase in the same quarter. Controls are states with no primary state minimum-wage increase in the event window (following the clean-control exclusion rule of \citealp{cengiz2019}). Because federal minimum-wage steps still occur during these windows and bind most control states, the simple cohort DiD below should be regarded an inference illustration rather than a clean causal minimum-wage design.

\citet{cengiz2019} treat employment counts by $\$0.25$ real wage bin (in 2016 dollars, top-coded at $\$30$ per hour) as the outcome.
We use the same counts to form state-quarter real-wage quantile curves (Remark~\ref{ex:quantile}), so that the outcome is a curve to which the staggered contrasts of Remark~\ref{rem:staggered} apply. 
The bin wages are treated as a
discrete distribution of jobs, and $Y_{i,t}(u)$ is the real wage (in 2016 dollars) at quantile
level $u\in\{0.05,\dots,0.70\}$. Upper quantiles are excluded because the \$30 top-code sets those quantiles equal to \$30 in almost every state, so the DiD contrast and its standard error are zero and Assumption~\ref{ass:nondeg} fails. The estimands are DiD contrasts of these
quantile curves relative to the quarter before the event ($t^*=-1$), over pre-treatment quarters $\{-12,\dots,-2\}$ and sixteen post-treatment quarters $\{+1,\dots,+16\}$ (omitting event quarter $0$). This is a different
target from the employment-bin analysis of \citet{cengiz2019}, and we do not claim that simultaneous
bands overturn their employment conclusions.
Inference uses $B=999$ Gaussian multipliers at the state level and $\alpha=0.05$.

\begin{figure}[!ht]
	\centering
	\includegraphics[width=\textwidth]{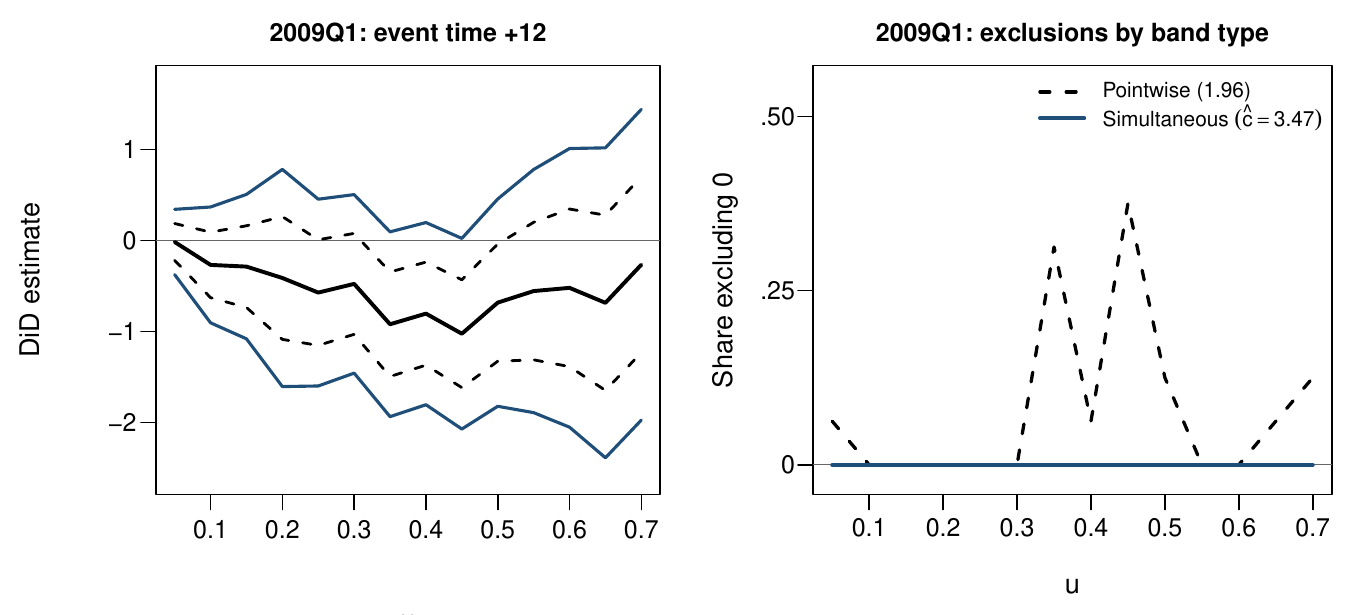}
	\caption{2009Q1 cohort DiD for real-wage quantile curves ($u\in\{0.05,\dots,0.70\}$, 2016 dollars). Left: average treated-minus-control change in the quantile curve at treatment time $+12$; dashed: pointwise $95\%$ band ($1.96$); solid: simultaneous $95\%$ band ($\hat c=3.47$, joint over all sixteen post-event quarters and all quantile levels $u$). Right: share of the sixteen post-event quarters whose band excludes zero, by quantile level~$u$.}
	\label{fig:cengiz_bands}
\end{figure}

We begin the analysis with the 2009Q1 cohort ($n_1=10$, $n_0=24$). Pointwise bands cover zero in $92.0\%$ of post-period$\times$quantile cells, whereas simultaneous bands cover zero in $100\%$ of those cells. The largest absolute post-treatment DiD contrast on the grid is $1.02$ (in 2016 dollars per hour), while the smallest equivalence thresholds are $\hat U_\infty=1.85$, $\delta_{\mathrm{B}}^*=1.39$, $\hat U_{\mathrm{mean}}=0.50$ and $\hat U_\RMS=0.57$. As illustrated in the left panel of Figure~\ref{fig:cengiz_bands}, the pointwise band excludes zero at several quantile levels while the simultaneous band for the same estimates covers zero throughout. The right panel reports, for each $u$, the share of the sixteen post periods whose band excludes zero. Pointwise exclusions reach $37.5\%$ of post periods at some $u$, and simultaneous exclusions are zero everywhere.

Two further date-cohorts show the same qualitative pattern (with the caveat that $n_1\in\{3,4\}$, so the sample size is small). For 2006Q4 ($n_1=4$, $n_0=24$), pointwise confidence bands cover zero in $85.3\%$ of the cells, whereas simultaneous bands cover zero in $97.3\%$ of all cells. For 1989Q1 ($n_1=3$, $n_0=39$), the corresponding numbers are $79.0\%$ (pointwise) and $93.8\%$ (simultaneous). In both cases $\max|\hat\theta_{\mathrm{post}}|$ ($2.22$ and $0.94$) remains of the same order as $\hat d_\infty$ ($1.25$ and $1.00$) and below $\hat U_\infty$ ($2.33$ and $2.41$), hence, the observed effects are plausibly due to violations of parallel trends.

\clearpage
\section{Additional simulation details and results} \label{sec:sim_appendix}

\subsection{DGP details} \label{sec:sim_dgp_details}

This subsection records the functional forms and baseline parameters used to implement~\eqref{eq:sim_dgp}. Unless stated otherwise, $p=0.5$, $\delta=\tau=\zeta=0.25$, $T=6$, $t^*=3$, $d=96$, $R=2000$ and $B=999$. The same Monte Carlo seeds are reused across values of~$c$, pre-trend designs, thresholds~$\delta$ and noise scales~$\sigma_\eta$.

The unit fixed effects and the time effects are implemented as
\[
\alpha_i(x)=a_{i,0}+a_{i,1}\sin(2\pi x)+a_{i,2}\cos(2\pi x),~
\begin{pmatrix}a_{i,0}\\a_{i,1}\\a_{i,2}\end{pmatrix}\Bigm|G_i\;\sim\;\Nc_3\!\left(\begin{pmatrix}0.5\,G_i\\0.2\,G_i\\0\end{pmatrix},\,\mathrm{diag}(1,\,0.25,\,0.25)\right),
\]
and
\[
\lambda_t(x)=0.1\,(t-t^*)+\bigl(1+0.05\,(t-t^*)\bigr)\sin(2\pi x),\qquad t=1,\dots,T.
\]
The unit fixed effects allow selection into treatment to shift both the level and the within-day profile of the curves, while the time effects are common calendar shocks. 

\noindent
The ATT is implemented as a localized evening reduction that phases in over post-treatment periods, in the spirit of a time-of-use tariff that cuts peak load.
For $t\in\Spost=\{4,5,6\}$,
\[
\ATT_t(x)=-0.5\,\bigl(1+0.2\,(t-t^*-1)\bigr)\exp\!\left(-\frac{(x-0.75)^2}{2\,(0.08)^2}\right).
\]
With $b_{t^*}\equiv0$ and $b_t\equiv0$ on $\Spost$, the designs on $\Spre=\{1,2\}$ are: exact parallel trends, $b_s\equiv0$; spike, $b_1(x)=c\,\exp\bigl(-(x-0.5)^2/(2\,(0.06)^2)\bigr)$ and $b_2=0.5\,b_1$; ridge, $b_1(x)=c\,\id(|x-0.5|\le0.1)$ and $b_2=0.5\,b_1$; flat, $b_1\equiv b_2\equiv c$. When $|\Spre|>2$ (the $T=10$ row, with $t^*=5$), the spike and the ridge remain on periods $1$ and $2$ only, and the flat deviation equals $c$ on every $s\in\Spre$.

\noindent
The model errors are AR(1) across periods with smooth within-day dependence, so that the covariance of $\Gp$ is nontrivial in both $t$ and $x$, sample paths satisfy Assumption~\ref{ass:sampling}(ii), and $\sigma_s(x)>0$ on $\Tc$. Specifically, for each unit~$i$,
\[
\eta_{i,1}=v_{i,1},\qquad \eta_{i,t}=\rho_t\,\eta_{i,t-1}+\sqrt{1-\rho_t^2}\,v_{i,t},\qquad t=2,\dots,T,
\]
with $\rho_t=0.5$. The innovations $v_{i,t}$ are i.i.d.\ centered Gaussian processes on $[0,1]$ with truncated Fourier (Karhunen-Lo\`eve) expansion
\[
v_{i,t}(x)=\sigma_\eta\sum_{k=1}^{K}\frac{1}{k^2}\Bigl(\zeta_{i,t,k}^{(1)}\sqrt{2}\sin(2\pi kx)+\zeta_{i,t,k}^{(2)}\sqrt{2}\cos(2\pi kx)\Bigr)+\sigma_0\,\zeta_{i,t,0},
\]
where $K=20$, $\sigma_\eta=0.5$, $\sigma_0=0.3$, and the coefficients $\zeta_{i,t,0},\zeta_{i,t,k}^{(1)},\zeta_{i,t,k}^{(2)}$ are i.i.d.\ standard normal. Quadratic decay in~$k$ yields continuously differentiable paths (Assumption~\ref{ass:sampling}(ii) with $\gamma=1$); the random intercept ensures $\sigma_s(x)>0$ on $\Tc$ (Assumption~\ref{ass:nondeg}).

When measurement error is present, $Z_{i,t,j}=Y_{i,t}(x_j)+e_{i,t,j}$ with within-curve $\mathrm{AR}(1)$ errors $e_{i,t,j}=\rho_e\,e_{i,t,j-1}+\sqrt{1-\rho_e^2}\,\sigma_e\,\eps_{i,t,j}$, $\eps_{i,t,j}\sim\Nc(0,1)$ i.i.d., $\rho_e=0.3$ and $\sigma_e=0.2$. Smoothing uses the Epanechnikov kernel $K(u)=\frac34(1-u^2)\id(|u|\le1)$ in the Nadaraya-Watson operator $S_h$. In the noisy runs, smoothing and band evaluation are carried out on the full grid without boundary trimming as the boundary bias is negligible here because $\ATT_t$ and $b_s$ are centered in the interior and nearly zero at $0$ and $1$.

\subsection{Additional simulation results}

\begin{figure}[t]
	\centering
	\includegraphics[width=0.75\textwidth]{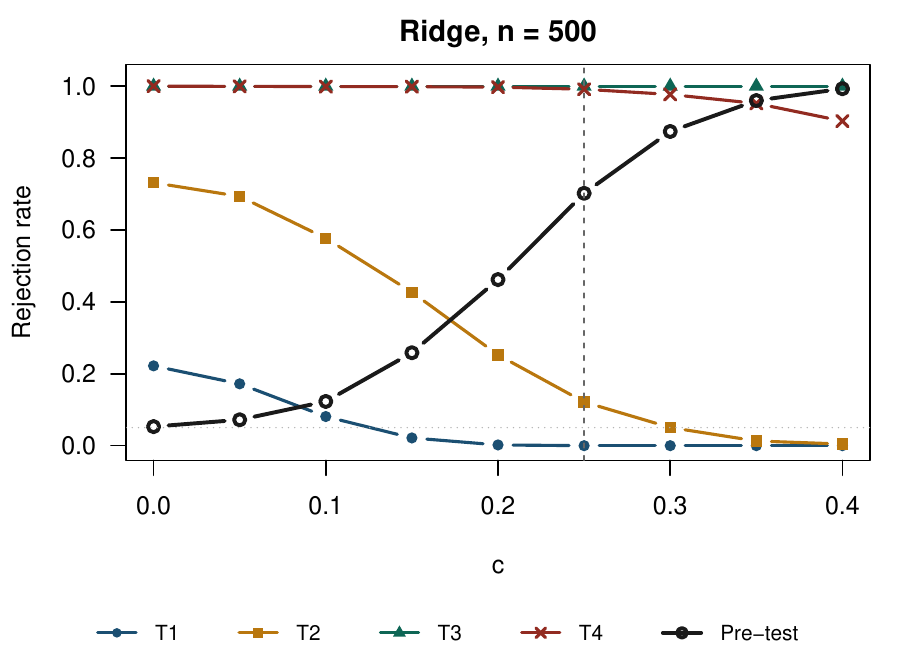}
	\caption{Equivalence and joint pre-test rejection rates versus~$c$ for the ridge design at $n=500$ ($\delta=\tau=\zeta=0.25$). The horizontal dotted line is $\alpha=0.05$ and the vertical dashed line is the sup-norm boundary $c=\delta$ (T3 and T4 are under their alternative at $c=0.25$).}
	\label{fig:sim_power_ridge}
\end{figure}

All designs below use $R=2000$ Monte Carlo iterations and $B=999$. As in Section~\ref{sec:sim_results}, ($\delta=\tau=\zeta=0.25$, $\sigma_\eta=0.5$, $T=6$, $d=96$, $p=0.5$). Figure~\ref{fig:sim_power_ridge} shows rejection rates for the ridge design at $n=500$ for the tests in Figure~\ref{fig:sim_power}. As $c$ increases, T1 falls to zero by $c=0.20$ and T2 crosses $\alpha$ near $c=0.30$. T3 stays at one, and T4 declines only for $c>\delta$. The pattern lies between spike and flat. 
At $c=\delta$, Table~\ref{tab:sim_ridge} gives a T2 rejection rate of $0.121$ at $n=500$, between the spike and flat rates in Table~\ref{tab:sim_boundary_main}; T3 and T4 remain powerful.

\begin{table}[H]
	\centering
	\caption{Ridge design at the boundary $c=\delta=\tau=\zeta=0.25$ ($R=2000$, $B=999$). Bold entries lie on the sup-norm null boundary; T3, T4 and the pre-test are under the alternative. Spike and flat rates are in Table~\ref{tab:sim_boundary_main}.}

	\label{tab:sim_ridge}
	\begin{tabular}{rrrrrr}
		\toprule
		$n$ & T1 & T2 & T3 & T4 & Pre-test \\
		\midrule
		500  & \textbf{0.000} & \textbf{0.121} & 1.000 & 0.992 & 0.702 \\
		1000 & \textbf{0.006} & \textbf{0.073} & 1.000 & 1.000 & 0.965 \\
		\bottomrule
	\end{tabular}
\end{table}

\noindent
Next, Tables~\ref{tab:sim_delta} and~\ref{tab:sim_sigma} vary the equivalence threshold~$\delta$ and the idiosyncratic scale~$\sigma_\eta$. Under exact parallel trends (PT), T1 rejection rises from $0$ at $\delta=0.10$ to $0.222$ at $\delta=0.25$ and $1.000$ at $\delta=0.50$. Halving $\sigma_\eta$ from $0.50$ to $0.25$ at fixed $\delta=0.25$ raises T1 rejection from $0.222$ to $0.986$ under exact PT and from $0.001$ to $0.045$ at the spike boundary. Low baseline T1 power therefore reflects the noise-to-threshold ratio. In Panel~B of Table~\ref{tab:sim_delta}, T3 boundary size under the flat design stays near $\alpha$ at both $\delta=0.10$ and $\delta=0.25$. Simultaneous coverage stays at $0.951$ throughout because the same seeds are used in each cell and $\delta$ does not affect post-treatment bands.

\begin{table}[H]
	\centering
	\caption{Sensitivity to the equivalence threshold at $n=500$ (continuous design, $\sigma_\eta=0.5$). Panel~A reports exact parallel trends ($c=0$, where simultaneous coverage is $0.951$ and the pre-test rejects at $0.053$ for all $\delta$). Panel~B reports the boundary $c=\delta$; bold entries lie on the relevant null boundary.}
	\label{tab:sim_delta}
	\begin{tabular}{lrrrrrr}
		\toprule
		Design & $\delta$ & T1 & T2 & T3 & T4 & Pre-test \\
		\midrule
		\multicolumn{7}{l}{\emph{Panel A: Exact parallel trends ($c=0$)}} \\
		Exact & 0.10 & 0.000 & 0.169 & 0.963 & 0.263 & 0.053 \\
		Exact & 0.25 & 0.222 & 0.732 & 1.000 & 1.000 & 0.053 \\
		Exact & 0.50 & 1.000 & 1.000 & 1.000 & 1.000 & 0.053 \\
		\midrule
		\multicolumn{7}{l}{\emph{Panel B: Equivalence boundary ($c=\delta$)}} \\
		Spike & 0.10 & \textbf{0.000} & \textbf{0.106} & 0.945 & 0.235 & 0.089 \\
		Flat  & 0.10 & \textbf{0.000} & \textbf{0.004} & \textbf{0.053} & \textbf{0.008} & 0.442 \\
		Spike & 0.25 & \textbf{0.001} & \textbf{0.216} & 1.000 & 0.998 & 0.514 \\
		Flat  & 0.25 & \textbf{0.000} & \textbf{0.002} & \textbf{0.053} & \textbf{0.023} & 1.000 \\
		\bottomrule
	\end{tabular}
\end{table}

\begin{table}[t]
	\centering
	\caption{Sensitivity to the error scale~$\sigma_\eta$ at $n=500$ ($\delta=0.25$). Columns under exact PT report $c=0$; spike columns report the boundary $c=\delta$.}
	\label{tab:sim_sigma}
	\begin{tabular}{rrrrrrr}
		\toprule
		$\sigma_\eta$ & Cov.\ (sim) & T1 (exact) & T2 (exact) & T1 (spike) & T2 (spike) & Pre-test (spike) \\
		\midrule
		0.50 & 0.951 & 0.222 & 0.732 & 0.001 & 0.216 & 0.514 \\
		0.25 & 0.951 & 0.986 & 0.995 & 0.045 & 0.092 & 0.977 \\
		\bottomrule
	\end{tabular}
\end{table}

\noindent
Table~\ref{tab:sim_noisy} reports the noisy spike design with and without Nadaraya-Watson smoothing. Without smoothing, the bootstrap still attains near-nominal coverage ($0.947$) because the grid is fixed and the standard errors absorb the measurement error, but the extra noise inflates the pointwise variance and raises the mean simultaneous critical value to $3.36$ (versus $3.06$ for continuous curves). As a result, T1 power under exact PT drops from $0.222$ to $0.018$, and T2 power falls from $0.732$ to $0.687$. Undersmoothing ($h=0.04$) keeps coverage at $0.951$, recovers most of that power ($0.158$ for T1, $0.727$ for T2), and keeps boundary rejection close to the continuous benchmark ($0.002$ and $0.239$). At $h=0.08$, smoothing bias lowers coverage to $0.926$ and raises boundary rejection to $0.018$ (T1) and $0.305$ (T2). Oversmoothing ($h=0.16$) collapses coverage to $0.487$ and pushes boundary rejection to $0.140$ and $0.513$. These results support undersmoothing relative to the features of~$\theta$.

\begin{table}[H]
	\centering
	\caption{Noisy spike design at $n=500$ ($\delta=0.25$). The first row applies the procedures directly to the raw noisy grid without smoothing; continuous curves are included for comparison. Subscripts $0$ and $\delta$ denote $c=0$ and $c=\delta$.}
	\label{tab:sim_noisy}
	\begin{tabular}{lrrrrrr}
		\toprule
		$h$ & Cov. & T1$_0$ & T2$_0$ & T1$_\delta$ & T2$_\delta$ & T3$_\delta$ \\
		\midrule
		none & 0.947 & 0.018 & 0.687 & 0.000 & 0.214 & 1.000 \\
		0.04 & 0.951 & 0.158 & 0.727 & 0.002 & 0.239 & 1.000 \\
		0.08 & 0.926 & 0.261 & 0.749 & 0.018 & 0.305 & 1.000 \\
		0.16 & 0.487 & 0.433 & 0.798 & 0.140 & 0.513 & 1.000 \\
		cont.\ & 0.951 & 0.222 & 0.732 & 0.001 & 0.216 & 1.000 \\
		\bottomrule
	\end{tabular}
\end{table}
\noindent
Table~\ref{tab:sim_robust} varies $T$, $d$ and $p$ under the spike design. Simultaneous coverage stays between $0.935$ and $0.951$, and the ordering of T1 and T2 is unchanged. Lengthening the panel to $T=10$ ($t^*=5$, $|\Spre|=4$) reduces T1 power under exact PT from $0.222$ to $0.009$, because the intersection-union maximum is taken over twice as many pre-treatment periods. Refining the grid to $d=192$ leaves the rates essentially unchanged; setting $p=0.2$ lowers coverage slightly to $0.935$ and reduces T1 and T2 power under exact PT.

\begin{table}[H]
	\centering
	\caption{Robustness to panel length, grid density and treatment share at $n=500$ (spike design, $\delta=0.25$). The $T=10$ row uses $t^*=5$ and $|\Spre|=4$; other rows use baseline $T=6$. Subscripts $0$ and $\delta$ denote $c=0$ and $c=\delta$.}
	\label{tab:sim_robust}
	\begin{tabular}{lrrrrrrrrrr}
		\toprule
		Specification & Cov. & T1$_0$ & T2$_0$ & T1$_\delta$ & T2$_\delta$ & T3$_0$ & T4$_0$ & T3$_\delta$ & T4$_\delta$ & Pre$_\delta$ \\
		\midrule
		Baseline & 0.951 & 0.222 & 0.732 & 0.001 & 0.216 & 1.000 & 1.000 & 1.000 & 0.998 & 0.514 \\
		$T=10$ & 0.946 & 0.009 & 0.632 & 0.000 & 0.230 & 1.000 & 1.000 & 1.000 & 1.000 & 0.329 \\
		$d=192$ & 0.951 & 0.220 & 0.732 & 0.001 & 0.215 & 1.000 & 1.000 & 1.000 & 0.998 & 0.514 \\
		$p=0.2$ & 0.935 & 0.014 & 0.538 & 0.000 & 0.221 & 1.000 & 0.986 & 1.000 & 0.959 & 0.336 \\
		\bottomrule
	\end{tabular}
\end{table}

In the following remark, we discuss some variants of the test procedures proposed here.
\begin{remark} \label{rem:variants}	
	\begin{enumerate}[(a)]
		\item \emph{Varying thresholds.} If larger deviations are tolerable in some parts of the curve (e.g., during the peak hours), $\delta$ in \eqref{eq:H_infty} can be replaced by a known continuous function $\delta(x)>0$. All results continue to hold after dividing $\hat\theta_s(x)$, $\hat\psi_{i,s}(x)$ and $\hat\sigma_s(x)$ by $\delta(x)$ and testing $d_\infty\ge1$. Similarly, the tests can be restricted to a closed subset of $\Tpre$, e.g., to some of the pre-treatment periods or to a part of the day.
		\item \emph{Asymptotically exact bootstrap test (T2-exact).} If $\Ec$ contains more than one point, (T2) is conservative at the boundary. An asymptotically exact alternative is based on the estimated extremal sets $\hat\Ec^\pm=\{(s,x)\in\Tpre:\pm\hat\theta_s(x)\ge\hat d_\infty-c_n\}$ with $c_n\to0$ and $\sqrt nc_n\to\infty$. It rejects $H^\infty_0$ if $\sqrt n(\hat d_\infty-\delta)$ is smaller than the conditional $\alpha$-quantile of $\max\{\sup_{x\in\hat\Ec^+}Z^*(x),\sup_{x\in\hat\Ec^-}(-Z^*(x))\}$ \citep{dette2020functional}, at the price of choosing the tuning parameter $c_n$. In  simulations (using $c_n=n^{-1/3}$), we find that in the designs and sample sizes considered here, this test has near-nominal size at the flat boundary, where (T2) is conservative, and it is liberal when the maximal deviation is localized. For instance, at the spike boundary, the empirical rejection rate is 39.9\% for $n=500$ and 22.8\% for $n=1000$. We therefore keep (T2) as the default sup-norm bootstrap.
		\item \emph{Alternative implementations.} In the tests for the maximum and the mean, \citet{dette2024testing} use the $\alpha$-quantile $\Qc_{\NF(\delta,v)}(\alpha)$ of the folded normal distribution, i.e., of the distribution of $|X|$ for $X\sim\Nc(\delta,v)$. In the present setting, the corresponding version of (T1) rejects $H^\infty_0$ if $|\hat\theta_s(x)|<\Qc_{\NF(\delta,\hat\sigma_s^2(x)/n)}(\alpha)$ for all $(s,x)\in\Tpre$, and analogously for (T3). For fixed $\delta>0$, $\Qc_{\NF(\delta,\sigma^2/n)}(\alpha)=\delta-z_{1-\alpha}\sigma/\sqrt n+o(n^{-1/2})$. In fact, the difference is exponentially small in $n$. Hence, these versions have the same asymptotic properties as (T1) and (T3). In finite samples, however, they are preferable if the threshold is not large compared with the standard error. For instance, if $\tau\le z_{1-\alpha}\hat\sigma_{\mathrm{mean}}/\sqrt n$, then (T3) cannot reject, whereas its folded normal version, which is optimal for a single normally distributed coefficient \citep[Section~4.2.1]{dette2024testing}, still has power. For the RMS, estimation of the asymptotic variance can be avoided by self-normalization. In the present setting, let $\varpi$ be a uniformly distributed random permutation of $\{1,\dots,n\}$, independent of the data, let $\hat\theta^{(\lambda)}$ denote the estimator \eqref{eq:estimator} computed from the units $\varpi(1),\dots,\varpi(\lfloor\lambda n\rfloor)$, $\lambda\in(0,1]$, and let $\hat d^2_\RMS(\lambda)=\norm{\hat\theta^{(\lambda)}}^2_{2,\mathrm{pre}}$. For a probability measure $\nu$ on $[\eps,1)$, $\eps\in(0,1)$, the self-normalized test rejects $H^\RMS_0$ if
		\begin{equation*}
			\hat d^2_\RMS(1)<\zeta^2+\Qc_{\Wb}(\alpha)\,\hat V_n,\qquad \hat V_n=\Bigl(\int\bigl(\hat d^2_\RMS(\lambda)-\hat d^2_\RMS(1)\bigr)^2\nu(\diff\lambda)\Bigr)^{1/2},
		\end{equation*}
		where $\Qc_{\Wb}(\alpha)$ is the $\alpha$-quantile of
		\begin{equation*}
			\Wb=\frac{\Bb(1)}{\bigl(\int(\Bb(\lambda)/\lambda-\Bb(1))^2\nu(\diff\lambda)\bigr)^{1/2}}
		\end{equation*}
		and $\Bb$ is a standard Brownian motion. The numerator and the denominator of $\Wb$ are independent, because $\Bb(\lambda)/\lambda-\Bb(1)=(\Bb(\lambda)-\lambda\Bb(1))/\lambda$ is a functional of a Brownian bridge. Hence, $\Wb$ has a continuous and symmetric distribution, which is easily simulated. Theorem~\ref{thm:equivalence}(d) also holds for this test. Its decision depends on the random permutation $\varpi$, which is needed because panel data are often sorted, e.g., by group.		
	\end{enumerate}
\end{remark}

The tables report (T1), the constrained bootstrap (T2), (T3), and the variance-estimator version of (T4). On the same replications, the folded-normal versions of (T1) and (T3) in Remark~\ref{rem:variants}(c) agree with these tests to Monte Carlo accuracy: the (T3) decisions coincide in every design, and the (T1) rates differ by at most one draw in $2000$. We therefore do not tabulate them. The self-normalized version of (T4) uses $\eps=0.20$ and the discrete uniform measure $\nu$ on $\{0.20,0.25,\ldots,0.95\}$, with $\Qc_{\Wb}(0.05)$ estimated from $10^5$ Brownian paths on a grid of $10^4$ steps. It loses substantial power without improving size: under exact parallel trends its rejection rate is $0.052$ at $n=100$ and $0.433$ at $n=200$, compared with $0.433$ and $0.873$ for the variance-estimator version, and at the flat boundary ($n=500$) its rejection rate is $0.017$ against $0.023$. 

\clearpage
\section{Proofs} \label{sec:proof}

Throughout, $C$ denotes a generic positive constant whose value may change from line to line, $p_1=p$ and $p_0=1-p$, and $\norm{X}_r=(\ex[|X|^r])^{1/r}$ for a random variable $X$. For a compact metric space $(\Kc,\rho)$ and $f\in C(\Kc)$, $\omega_f(\eta)=\sup\{|f(u)-f(v)|:\rho(u,v)\le\eta\}$ denotes the modulus of continuity. On $\Tc=\Sc\times[0,1]$ and its subsets we use the metric $\rho((s,x),(s',y))=|x-y|+\id(s\neq s')$. For statistics that depend on the data and on the multipliers $\xi_i$ (or on the permutation $\varpi$), $\prs$ and $\exs$ denote probability and expectation conditionally on the data. We say that $Z^*_n\convw Z$ conditionally in probability if $\sup_{h\in\BL}|\exs[h(Z^*_n)]-\ex[h(Z)]|\to0$ in outer probability, where $\BL$ is the set of functions with values in $[-1,1]$ and Lipschitz constant at most one on the respective space \citep[Section~2.9]{van1996weak}. Measurability issues can be handled with outer probabilities as in \citet{van1996weak} and are suppressed. Bootstrap quantiles are the exact conditional quantiles, i.e., $B=\infty$.

\subsection{Auxiliary results}

The following auxiliary results are known or minor adaptations of known results. We state them in the form in which they are used below. Lemma~\ref{lem:jm} is the central limit theorem for random elements of $C(\Kc)$ of \citet{jain1975central}. Lemma~\ref{lem:ylvisaker} is a consequence of Ylvisaker's theorem on the absence of atoms in the distribution of the maximum of a Gaussian process \citep{ylvisaker1968note,azais2005distribution}; quantitative versions are the anti-concentration inequalities of \citet{chernozhukov2014anti}. Lemmas~\ref{lem:quantile} and~\ref{lem:bootquantile} are one-sided versions of the classical results on the convergence of quantiles and on the validity of bootstrap quantiles \citep[Lemmas~21.2 and~23.3]{vandervaart1998asymptotic}; the one-sided versions are needed for tests that are only asymptotically conservative. Lemma~\ref{lem:supnorm}(c) is the Hadamard directional differentiability of the supremum norm \citep{carcamo2020directional}, combined with the delta method for directionally differentiable maps \citep{fang2019inference}. Its elementary parts (a) and (b) are needed for the constrained bootstrap test (T2), whose bootstrap statistic is centered at the random function $\hat\theta^{\mathrm{c}}$ instead of $\theta$. Lemma~\ref{lem:smoothing} collects standard properties of the Nadaraya-Watson smoother on an equidistant grid \citep[Chapter~1]{tsybakov2009introduction}, stated for fixed $d$ and $h$. Its part (c), a uniform moment bound for kernel-weighted sums of errors that satisfy the moment condition of Assumption~\ref{ass:measurement}(iii), is derived by applying the maximal inequality in Theorem~2.2.4 of \citet{van1996weak}. Lemma~\ref{lem:rosenthal} is a direct consequence of Rosenthal's inequality \citep{rosenthal1970subspaces}.

\begin{lemma}[\citealp{jain1975central}] \label{lem:jm}
	Let $(\Kc,\rho)$ be a compact metric space such that
	\[
	\int_0^1\sqrt{\log N(\Kc,\rho,\eta)}\diff\eta<\infty,
	\]
	where $N(\Kc,\rho,\eta)$ is the minimal number of $\rho$-balls of radius $\eta$ that cover $\Kc$. Let $X,X_1,X_2,\dots$ be i.i.d.\ random elements of $C(\Kc)$ with $\ex[X(u)]=0$ and $\ex[X(u)^2]<\infty$ for all $u\in\Kc$, and suppose that $|X(u)-X(v)|\le M\rho(u,v)$ for all $u,v\in\Kc$, where $\ex[M^2]<\infty$. Then $n^{-1/2}\sum_{i=1}^nX_i\convw\mathbb{X}$ in $C(\Kc)$, where $\mathbb{X}$ is a centered Gaussian process with continuous sample paths and the covariance kernel of $X$.
\end{lemma}

\begin{lemma} \label{lem:ylvisaker}
	Let $X$ be a centered Gaussian process with continuous sample paths on a compact metric space $\Kc$.
	\begin{enumerate}[(a)]
		\item If $\var\big(X(u)\big)>0$ for all $u\in\Kc$, then the distribution function of $\max_{u\in\Kc}X(u)$ is continuous.
		\item If $\var\big(X(u)\big)>0$ for some $u\in\Kc$, then the distribution function of $\max_{u\in\Kc}|X(u)|$ is continuous.
	\end{enumerate}
\end{lemma}
	
\begin{proof}
	(a) The variance function $u\mapsto\var\big(X(u)\big)$ is continuous, because almost sure convergence of centered normal random variables implies convergence of their variances. Hence, it is bounded away from zero on the compact set $\Kc$. Moreover, $X$ is separable, as its sample paths are continuous, and $\max_uX(u)$ is finite. By Theorem~4.1 of \citet{azais2005distribution}, which extends Ylvisaker's theorem \citep{ylvisaker1968note}, the distribution of $\max_uX(u)$ has a locally bounded Lebesgue density.
	
	(b) Let $M=\max_{u\in\Kc}|X(u)|$, let $\Kc_0=\{u\in\Kc:\var\big(X(u)\big)=0\}$, which is closed, and let $\Kc_k=\{u\in\Kc:\var\big(X(u)\big)\ge1/k\}$, $k\in\N$, which are compact. As $X$ vanishes almost surely at every point of $\Kc_0$, it vanishes almost surely on a countable dense subset of $\Kc_0$ and hence, by continuity, on $\Kc_0$. First, $\pr(M=0)\le\pr(X(u)=0)=0$ for a point $u$ with $\var\big(X(u)\big)>0$. Second, let $q>0$. On the event $\{M=q\}$, the maximum is attained at some point $u^*$ with $|X(u^*)|=q>0$, so that, almost surely, $u^*\notin\Kc_0$ and hence $u^*\in\Kc_k$ and $\max_{u\in\Kc_k}|X(u)|=q$ for some $k$. Consequently,
	\[
	\pr(M=q)\le\sum_{k\in\N:\Kc_k\neq\emptyset}\pr\Bigl(\max_{(u,\iota)\in\Kc_k\times\{-1,1\}}\iota X(u)=q\Bigr)=0
	\]
	by part (a), applied to the process $(u,\iota)\mapsto\iota X(u)$ on the compact set $\Kc_k\times\{-1,1\}$.
\end{proof}

\begin{lemma} \label{lem:quantile}
	Let $\Tb_n$ be real-valued statistics with $\Tb_n\convw \Tb$, where $\Tb$ has a continuous distribution function $F$. Let $\beta\in(0,1)$, $q_\beta=\inf\{q:F(q)\ge\beta\}$ and $q^+_\beta=\sup\{q:F(q)\le\beta\}$, and let $\hat q_n$ be random variables.
	\begin{enumerate}[(a)]
		\item If $\pr(\hat q_n\le q_\beta^++\eta)\to1$ for every $\eta>0$, then $\limsup_n\pr(\Tb_n<\hat q_n)\le\limsup_n\pr(\Tb_n\le\hat q_n)\le\beta$.
		\item If $\pr(\hat q_n\ge q_\beta-\eta)\to1$ for every $\eta>0$, then $\liminf_n\pr(\Tb_n\le\hat q_n)\ge\liminf_n\pr(\Tb_n<\hat q_n)\ge\beta$.
	\end{enumerate}
\end{lemma}

\begin{proof}
	By continuity of $F$, $q_\beta\le q^+_\beta$ are finite and $F(q_\beta)=F(q^+_\beta)=\beta$, and $\pr(\Tb_n\le q)\to F(q)$ as well as $\pr(\Tb_n<q)\to F(q)$ for every $q\in\R$. For (a), $\pr(\Tb_n\le\hat q_n)\le\pr(\Tb_n\le q^+_\beta+\eta)+\pr(\hat q_n>q^+_\beta+\eta)\to F(q^+_\beta+\eta)$, which converges to $\beta$ as $\eta\downarrow0$. For (b), $\pr(\Tb_n<\hat q_n)\ge\pr(\Tb_n<q_\beta-\eta)-\pr(\hat q_n<q_\beta-\eta)\to F(q_\beta-\eta)$, which converges to $\beta$ as $\eta\downarrow0$.
\end{proof}

\begin{lemma} \label{lem:bootquantile}
	Let $\Tb$ have a continuous distribution function $F$, $\beta\in(0,1)$, and let $\bar \Tb^*_n\convw \Tb$ conditionally in probability. Let $\Tb^*_n$ be bootstrap statistics with conditional $\beta$-quantiles $\hat q^*_n$, and let $q_\beta$, $q_\beta^+$ be as in Lemma~\ref{lem:quantile}.
	\begin{enumerate}[(a)]
		\item If $\prs(\Tb^*_n>\bar \Tb^*_n+\eta)\convp0$ for every $\eta>0$, then $\pr(\hat q^*_n\le q^+_\beta+\eta)\to1$ for every $\eta>0$.
		\item If $\prs(\Tb^*_n<\bar \Tb^*_n-\eta)\convp0$ for every $\eta>0$, then $\pr(\hat q^*_n\ge q_\beta-\eta)\to1$ for every $\eta>0$.
	\end{enumerate}
	In particular, both conclusions hold if $\Tb^*_n\convw \Tb$ conditionally in probability.
\end{lemma}

\begin{proof}
	We first show that $\prs(\bar \Tb^*_n\le q)\convp F(q)$ for every $q\in\R$. For $\eta>0$, let $g^+_\eta(t)=\min\{1,\max\{0,(q+\eta-t)/\eta\}\}$ and $g^-_\eta(t)=g^+_\eta(t+\eta)$. These functions are bounded and Lipschitz, and $g^-_\eta\le\id(\cdot\le q)\le g^+_\eta$. Hence $\exs[g^-_\eta(\bar \Tb^*_n)]\le\prs(\bar \Tb^*_n\le q)\le\exs[g^+_\eta(\bar \Tb^*_n)]$, where the bounds converge in probability to $\ex[g^\pm_\eta(\Tb)]\in[F(q-\eta),F(q+\eta)]$, and the claim follows from the continuity of $F$. 
	
	For (a), $\prs(\Tb^*_n\le q^+_\beta+\eta)\ge\prs(\bar \Tb^*_n\le q^+_\beta+\eta/2)-\prs(\Tb^*_n>\bar \Tb^*_n+\eta/2)\convp F(q^+_\beta+\eta/2)>\beta$, by the definition of $q^+_\beta$. Thus, with probability tending to one, the conditional distribution function of $\Tb^*_n$ exceeds $\beta$ at $q^+_\beta+\eta$, i.e., $\hat q^*_n\le q^+_\beta+\eta$. 
	
	Similarly, for (b), $\prs(\Tb^*_n<q_\beta-\eta)\le\prs(\bar \Tb^*_n<q_\beta-\eta/2) + \prs(\Tb^*_n<\bar \Tb^*_n-\eta/2) \convp F(q_\beta-\eta/2)<\beta$, which implies $\hat q^*_n\ge q_\beta-\eta$ with probability tending to one.
\end{proof}

\begin{lemma} \label{lem:supnorm}
	Let $(\Kc,\rho)$ be a compact metric space, $\theta\in C(\Kc)$ with $d=\norm{\theta}_\infty>0$, and $\Ec^\pm=\{u\in\Kc:\pm\theta(u)=d\}$, at least one of which is non-empty. For $f\in C(\Kc)$ let
	\[
	\phi'_\theta(f)=\max\Bigl\{\sup_{u\in\Ec^+}f(u),\ \sup_{u\in\Ec^-}\bigl(-f(u)\bigr)\Bigr\},
	\]
	with the convention $\sup\emptyset=-\infty$. For $\eps>0$, let $\Ec^\pm(\eps)=\{u\in\Kc:\pm\theta(u)\ge d-\eps\}$, let $r^\pm(\eps)=\sup_{u\in\Ec^\pm(\eps)}\dist(u,\Ec^\pm)$, with the conventions $\sup\emptyset=0$ and $\dist(u,\emptyset)=\infty$, and let $r(\eps)=\max\{r^+(\eps),r^-(\eps)\}$.
	\begin{enumerate}[(a)]
		\item There is $\eps_0\in(0,2d/3)$ such that $r(\eps)<\infty$ for $\eps\in(0,\eps_0)$, and $r(\eps)\to0$ as $\eps\downarrow0$.
		\item For $\eps\in(0,\eps_0)$, $f\in C(\Kc)$ and $t>0$ with $t\norm{f}_\infty\le\eps/2$,
		\[
		\phi'_\theta(f)\le\frac{\norm{\theta+tf}_\infty-d}{t}\le\phi'_\theta(f)+\omega_f(r(\eps)).
		\]
		\item If $Z_n\convw Z$ in $C(\Kc)$, then $\sqrt n(\norm{\theta+Z_n/\sqrt n}_\infty-d)-\phi'_\theta(Z_n)\convp0$ and $\sqrt n(\norm{\theta+Z_n/\sqrt n}_\infty-d)\convw\phi'_\theta(Z)$.
	\end{enumerate}
\end{lemma}

\begin{proof}
	(a) We consider $\Ec^+$ and $r^+$; the arguments for $\Ec^-$ and $r^-$ are the same. If $\Ec^+=\emptyset$, then $\max_{u\in\Kc}\theta(u)<d$, because the maximum is attained by compactness and continuity. Hence, $\Ec^+(\eps)=\emptyset$ and $r^+(\eps)=0$ for all $\eps<d-\max_u\theta(u)$. If $\Ec^+\neq\emptyset$, then $r^+(\eps)\le\operatorname{diam}(\Kc)<\infty$ for all $\eps>0$, and it remains to show that $r^+(\eps)\to0$ as $\eps\downarrow0$. Otherwise, there are $\eta>0$, $\eps_k\downarrow0$ and $u_k\in\Ec^+(\eps_k)$ with $\dist(u_k,\Ec^+)\ge\eta$ for all $k$. By compactness, a subsequence of $(u_k)$ converges to some $u\in\Kc$. As $\theta(u_k)\ge d-\eps_k$ and $\theta$ is continuous, $\theta(u)\ge d$, i.e., $u\in\Ec^+$. As $\dist(\cdot,\Ec^+)$ is continuous, $\dist(u,\Ec^+)\ge\eta>0$, a contradiction. The claim follows with $\eps_0\in(0,2d/3)$ smaller than $d-\max_u\theta(u)$ if $\Ec^+=\emptyset$, and smaller than $d+\min_u\theta(u)$ if $\Ec^-=\emptyset$.

	(b) For $u\in\Ec^+$, $\norm{\theta+tf}_\infty\ge\theta(u)+tf(u)=d+tf(u)$, and for $u\in\Ec^-$, $\norm{\theta+tf}_\infty\ge-\theta(u)-tf(u)=d-tf(u)$, which gives the lower bound. For the upper bound, note that $\norm{\theta+tf}_\infty\ge d-t\norm{f}_\infty\ge d-\eps/2$, whereas $|\theta(u)+tf(u)|<d-\eps+\eps/2$ for $u\notin\Ec^+(\eps)\cup\Ec^-(\eps)$. Hence, the supremum of $|\theta+tf|$ is attained on $\Ec^+(\eps)\cup\Ec^-(\eps)$. Let $u\in\Ec^+(\eps)$. Then $\theta(u)+tf(u)\ge d-3\eps/2>0$ and $\theta(u)\le d$, so that $|\theta(u)+tf(u)|\le d+tf(u)$. Moreover, $\Ec^+\neq\emptyset$ by the choice of $\eps_0$, and, as $\Ec^+$ is compact, there is $v\in\Ec^+$ with $\rho(u,v)=\dist(u,\Ec^+)\le r(\eps)$, so that $f(u)\le f(v)+\omega_f(r(\eps))\le\sup_{u\in\Ec^+}f(u)+\omega_f(r(\eps))$. Treating $u\in\Ec^-(\eps)$ analogously gives the upper bound.

	(c) Fix $\eps\in(0,\eps_0)$. Since $\pr(\norm{Z_n}_\infty>\sqrt n\eps/2)\to0$, part (b) with $t=n^{-1/2}$ yields, with probability tending to one,
	\[
	0\le\sqrt n\bigl(\norm{\theta+Z_n/\sqrt n}_\infty-d\bigr)-\phi'_\theta(Z_n)\le\omega_{Z_n}(r(\eps)).
	\]
	Since $f\mapsto\omega_f(r)$ is continuous on $C(\Kc)$, the portmanteau theorem gives, for every $\eta>0$,
	\[
	\limsup_{n\to\infty}\pr\bigl(\omega_{Z_n}(r(\eps))\ge\eta\bigr)\le\pr\bigl(\omega_Z(r(\eps))\ge\eta\bigr),
	\]
	and the right-hand side tends to zero as $\eps\downarrow0$ by (a) and the uniform continuity of the sample paths of $Z$ on the compact set $\Kc$. This proves the first claim, and the second follows from the continuous mapping theorem, since $|\phi'_\theta(f)-\phi'_\theta(g)|\le\norm{f-g}_\infty$.
\end{proof}

\begin{lemma} \label{lem:smoothing}
	Let $K$ be as in Section~\ref{sec:discrete}, let $\kappa=\norm{K}_\infty$, let $L_K$ denote the Lipschitz constant of $K$, and let $c_K=4(\kappa+3L_K)$. Let $d\in\N$ and $h\in(0,1/2]$ with $dh\ge c_K$. Then $D(x)=(dh)^{-1}\sum_{k=1}^dK((x_k-x)/h)\ge1/4$ for all $x\in[0,1]$. In particular, the weights $w_j(x)$ are well defined, non-negative, sum to one and vanish if $|x_j-x|>h$. Moreover:
	\begin{enumerate}[(a)]
		\item $\norm{S_hf-f}_\infty\le\omega_f(h)$ for all $f\in\C$.
		\item If $f\in\C$ is differentiable and $f'$ is Lipschitz continuous with constant $L_f$, then $\sup_{x\in[h,1-h]}|(S_hf)(x)-f(x)|\le L_fh^2/2+C\norm{f'}_\infty/d$, where $C$ only depends on $K$.
		\item Let $\xi=(\xi_1,\dots,\xi_d)^\top$ be a random vector with $\ex[|a^\top\xi|^r]\le C_\xi\norm{a}_2^r$ for all $a\in\R^d$, for some $r\ge2$ and $C_\xi<\infty$. Then
		\[
		\Bigl\|\sup_{x\in[0,1]}\Bigl|\sum_{j=1}^dw_j(x)\xi_j\Bigr|\Bigr\|_r\le C\,C_\xi^{1/r}\bigl(dh^{1+2/r}\bigr)^{-1/2},
		\]
		where $C$ only depends on $K$ and $r$.
	\end{enumerate}
\end{lemma}

\begin{proof}	
	Let $\Delta=1/(dh)$. As $\int_{-1}^1K(u)\diff u=1$, we have $\kappa\ge1/2$ and hence $c_K\ge2$, so that $dh\ge2$ and $\Delta\le1/2$. We use the following bound for Riemann sums. Let $g$ be Lipschitz continuous with constant $L_g$, and let $v_k=v_0+k\Delta$, $k=0,\dots,m$, with $(m+1)\Delta\le3$. Then
	\begin{equation}\label{eq:riemann}
		\Bigl|\Delta\sum_{k=0}^mg(v_k)-\int_{v_0}^{v_0+(m+1)\Delta}g(v)\diff v\Bigr|\le\sum_{k=0}^m\int_{v_k}^{v_k+\Delta}|g(v_k)-g(v)|\diff v\le L_g(m+1)\Delta^2\le3L_g\Delta.
	\end{equation}
	
	\emph{Lower bound on $D$.} Let $x\in[0,1/2]$; the case $x\in(1/2,1]$ follows by symmetry. The points $(x_k-x)/h$, $k=1,\dots,d$, form an equidistant grid with spacing $\Delta$, whose smallest element $(1/d-x)/h$ is at most $\Delta$ and whose largest element $(1-x)/h$ is at least $1$. Hence, the grid points in $[0,1]$ are of the form $v_k=v_0+k\Delta$, $k=0,\dots,m$, with $v_0\in[0,\Delta]$, $v_0+(m+1)\Delta>1$ and $(m+1)\Delta\le1+\Delta\le2$. As $K\ge0$, \eqref{eq:riemann} yields
	\begin{align*}
		D(x)&\ge\Delta\sum_{k=0}^mK(v_k)\ge\int_{v_0}^{v_0+(m+1)\Delta}K(v)\diff v-3L_K\Delta\\
		&\ge\int_\Delta^1K(v)\diff v-3L_K\Delta\ge\frac12-(\kappa+3L_K)\Delta,
	\end{align*}
	where we used $\int_0^1K(v)\diff v=1/2$ by symmetry. Hence, $D(x)\ge1/4$, as $(\kappa+3L_K)\Delta\le(\kappa+3L_K)/c_K=1/4$. The remaining claims about the weights follow from $K\ge0$ and the support of $K$.
	
	(a) By the properties of the weights, $|(S_hf)(x)-f(x)|\le\sum_jw_j(x)|f(x_j)-f(x)|\le\omega_f(h)$ for every $x\in[0,1]$.
	
	(b) Let $x\in[h,1-h]$. By Taylor's theorem, $f(x_j)-f(x)=f'(x)(x_j-x)+R_j(x)$ with $|R_j(x)|\le L_f(x_j-x)^2/2\le L_fh^2/2$ whenever $w_j(x)\neq0$. Hence,
	\[
	|(S_hf)(x)-f(x)|\le\norm{f'}_\infty\Bigl|\sum_{j=1}^dw_j(x)(x_j-x)\Bigr|+\frac{L_fh^2}{2},
	\]
	and $\sum_{j}w_j(x)(x_j-x)=hD(x)^{-1}\Delta\sum_{j}g((x_j-x)/h)$, where $g(v)=vK(v)$ has support $[-1,1]$, is Lipschitz with constant $L_g\le\kappa+L_K$ and satisfies $\int g(v)\diff v=0$ by the symmetry of $K$. Since $x\in[h,1-h]$, the smallest point $(1/d-x)/h$ of the grid $(x_j-x)/h$, $j=1,\dots,d$, is at most $-1+\Delta$, and the largest point is at least $1$. Thus, the grid points in $[-1,1]$ are of the form $v_k=v_0+k\Delta$, $k=0,\dots,m$, with $v_0\in[-1,-1+\Delta]$, $v_0+(m+1)\Delta>1$ and $(m+1)\Delta\le2+\Delta\le3$. As $g$ vanishes outside $[-1,1]$, \eqref{eq:riemann} yields
	\[
	\Bigl|\Delta\sum_{j=1}^dg\Bigl(\frac{x_j-x}{h}\Bigr)\Bigr|\le\Bigl|\int_{v_0}^1g(v)\diff v\Bigr|+3L_g\Delta=\Bigl|\int_{-1}^{v_0}g(v)\diff v\Bigr|+3L_g\Delta\le(\kappa+3L_g)\Delta.
	\]
	As $D(x)\ge1/4$ and $h\Delta=1/d$, the claim follows with $C=4(\kappa+3L_g)$.
	
	(c) We have $\sum_jw_j(x)\xi_j=N(x)/D(x)$ with $N(x)=(dh)^{-1}\sum_{j=1}^dK((x_j-x)/h)\xi_j$, which has continuous sample paths. As $D\ge1/4$ on $[0,1]$, it suffices to bound $\sup_{x\in[0,1]}|N(x)|$. For $x,x'\in[0,1]$, $N(x)-N(x')=\sum_ja_j\xi_j$ with $a_j=(dh)^{-1}\{K((x_j-x)/h)-K((x_j-x')/h)\}$. At most $2(2dh+1)\le6dh$ of these coefficients are non-zero, and $|a_j|\le(dh)^{-1}\min\{2\kappa,L_K|x-x'|/h\}$. Bounding $N(x)$ in the same way, the assumption on $\xi$ yields
	\begin{equation}\label{eq:increments}
		\norm{N(x)-N(x')}_r\le A\min\Bigl\{1,\frac{|x-x'|}{h}\Bigr\},\qquad \norm{N(x)}_r\le A,\qquad A=C\,C_\xi^{1/r}(dh)^{-1/2},
	\end{equation}
	with $C$ only depending on $K$. Hence, the process $N/A$ satisfies the condition of Theorem~2.2.4 of \citet{van1996weak} for the $L^r$-norm, i.e., the Orlicz norm with $\psi(t)=t^r$, and the metric $\rho_h(x,x')=\min\{1,|x-x'|/h\}$ on $[0,1]$. A set of points in $[0,1]$ whose pairwise $\rho_h$-distances exceed $\eps\in(0,1)$ has at most $1+1/(\eps h)\le2/(\eps h)$ elements, and no two points have a $\rho_h$-distance larger than one. Hence, the packing numbers in that theorem are at most $2/(\eps h)$ for $\eps\in(0,1)$ and equal to one for $\eps=1$, and the theorem, applied with $\eta=\delta=1$, yields
	\[
	\Bigl\|\sup_{x,x'\in[0,1]}|N(x)-N(x')|\Bigr\|_r\le C A\Bigl\{\int_0^1\Bigl(\frac{2}{\eps h}\Bigr)^{1/r}\diff\eps+1\Bigr\}\le C A h^{-1/r},
	\]
	with $C$ only depending on $K$ and $r$. As $\norm{N(0)}_r\le A$ and $h^{-1/r}(dh)^{-1/2}=(dh^{1+2/r})^{-1/2}$, this proves the claim.
\end{proof}

\begin{lemma} \label{lem:rosenthal}
	Let $r\ge2$, and let $\eta_1,\dots,\eta_m$ be independent and centered random vectors in $\R^d$ such that, for all $a\in\R^d$ and $i=1,\dots,m$, $\ex[|a^\top\eta_i|^r]\le C_\eta\norm{a}_2^r$. Then, for every $c\in\R^m$, the vector $\xi=\sum_{i=1}^mc_i\eta_i$ satisfies
	\[
	\ex[|a^\top\xi|^r]\le2C_rC_\eta\Bigl(\sum_{i=1}^mc_i^2\Bigr)^{r/2}\norm{a}_2^r\qquad\text{for all }a\in\R^d,
	\]
	where $C_r$ is the constant in Rosenthal's inequality.
\end{lemma}

\begin{proof}
	Fix $a\in\R^d$. The random variables $c_ia^\top\eta_i$ are independent and centered, and $\ex[(a^\top\eta_i)^2]\le(\ex[|a^\top\eta_i|^r])^{2/r}\le C_\eta^{2/r}\norm{a}_2^2$. Rosenthal's inequality yields
	\begin{align*}
		\ex[|a^\top\xi|^r]&\le C_r\Bigl\{\Bigl(\sum_ic_i^2\,\ex[(a^\top\eta_i)^2]\Bigr)^{r/2}+\sum_i|c_i|^r\,\ex[|a^\top\eta_i|^r]\Bigr\}\\
		&\le C_rC_\eta\norm{a}_2^r\Bigl\{\Bigl(\sum_ic_i^2\Bigr)^{r/2}+\sum_i|c_i|^r\Bigr\},
	\end{align*}
	and $\sum_i|c_i|^r\le(\sum_ic_i^2)^{r/2}$ for $r\ge2$.
\end{proof}

\subsection{Proofs for identification and estimation}

\begin{proof}[Proof of Proposition~\ref{prop:identification}]
	Fix $x\in[0,1]$ and $s\in\Sc$. By Assumption~\ref{ass:identification}(ii), $\mu_{1,s}(x)=\ex[Y^{(1)}_{i,s}(x)-Y^{(1)}_{i,t^*}(x)\mid G_i=1]$ and $\mu_{0,s}(x)=\ex[Y^{(0)}_{i,s}(x)-Y^{(0)}_{i,t^*}(x)\mid G_i=0]$. By (iii) with $t=t^*$, $\ex[Y^{(1)}_{i,t^*}(x)\mid G_i=1]=\ex[Y^{(0)}_{i,t^*}(x)\mid G_i=1]$. For $s\in\Spost$, $\ex[Y^{(1)}_{i,s}(x)\mid G_i=1]=\ATT_s(x)+\ex[Y^{(0)}_{i,s}(x)\mid G_i=1]$ by the definition of $\ATT_s$, and for $s\in\Spre$, $\ex[Y^{(1)}_{i,s}(x)\mid G_i=1]=\ex[Y^{(0)}_{i,s}(x)\mid G_i=1]$ by (iii). Hence $\mu_{1,s}(x)=\ATT_s(x)\id(s\in\Spost)+\ex[Y^{(0)}_{i,s}(x)-Y^{(0)}_{i,t^*}(x)\mid G_i=1]$ and $\theta_s(x)=\ATT_s(x)\id(s\in\Spost)+b_s(x)$. Under (iv), $b_s\equiv0$.
\end{proof}

\begin{proof}[Proof of Proposition~\ref{prop:twfe} and of Remark~\ref{rem:wild}]
	Fix $x$, which we suppress in the notation, set $\beta_{t^*}=0$, and assume $n_0,n_1\ge1$. (a) Let $\mathcal{M}$ denote the set of arrays $(m_{i,t})$ of the form $m_{i,t}=\alpha_i+\lambda_t+\beta_tG_i$, i.e., the set of possible fitted values of \eqref{eq:twfe}. Then $\mathcal{M}$ is the set of arrays of the form $m_{i,t}=a_i+c_{G_i,t}$ with $a\in\R^n$ and $c\in\R^{2\times T}$. Indeed, $\alpha_i+\lambda_t+\beta_tG_i=a_i+c_{G_i,t}$ with $a=\alpha$, $c_{0,t}=\lambda_t$ and $c_{1,t}=\lambda_t+\beta_t$. Conversely, $a_i+c_{G_i,t}=\alpha_i+\lambda_t+\beta_tG_i$ with $\lambda_t=c_{0,t}$, $\kappa=c_{1,t^*}-c_{0,t^*}$, $\beta_t=c_{1,t}-c_{0,t}-\kappa$ (so that $\beta_{t^*}=0$) and $\alpha_i=a_i+\kappa G_i$. In any such representation, $\beta_s=(c_{1,s}-c_{1,t^*})-(c_{0,s}-c_{0,t^*})$, where $c_{g,s}-c_{g,t^*}=m_{i,s}-m_{i,t^*}$ for every unit $i$ with $G_i=g$. Hence, $\beta$ is uniquely determined by $m\in\mathcal{M}$ (whereas $\alpha$ and $\lambda$ are only determined up to a common additive constant), and the OLS estimator of $\beta$ is determined by the OLS fit, which minimizes $\sum_{i,t}(Y_{i,t}-a_i-c_{G_i,t})^2$. This problem separates into two balanced two-way layouts, one for each group. In group $g$, the minimizers satisfy $c_{g,t}-c_{g,t'}=\bar Y_{g,t}-\bar Y_{g,t'}$ with $\bar Y_{g,t}=n_g^{-1}\sum_{i:G_i=g}Y_{i,t}$, and the residuals are $\hat u_{i,t}=Y_{i,t}-\bar Y_{i\cdot}-\bar Y_{G_i,t}+\bar Y_{G_i,\cdot}$, where $\bar Y_{i\cdot}$ and $\bar Y_{g,\cdot}$ denote the averages over $t$. Consequently,
	\[
	\hat\beta_s=(\bar Y_{1,s}-\bar Y_{1,t^*})-(\bar Y_{0,s}-\bar Y_{0,t^*})=\hat\theta_s.
	\]
	The equivalence with pooled OLS after double demeaning is the Frisch-Waugh-Lovell theorem.
		
	(b) By (a), $\hat\beta_s=\sum_{i=1}^nc_{i,s}^\top Y_i$ with $Y_i=(Y_{i,1},\dots,Y_{i,T})^\top$, $c_{i,s}=a_i(e_s-e_{t^*})$, $a_i=G_i/n_1-(1-G_i)/n_0$, and unit vectors $e_t\in\R^T$. Since the coefficients of a linear map are unique, $c_{i,s}^\top$ is the row of $(X^\top X)^{-1}X_i^\top$ corresponding to $\beta_s$, for any full-rank design matrix $X$ of \eqref{eq:twfe} (i.e., after a normalization of the fixed effects) with blocks $X_i$, and the same holds for the double-demeaned design. The CR0 estimator is $(X^\top X)^{-1}(\sum_iX_i^\top\hat u_i\hat u_i^\top X_i)(X^\top X)^{-1}$, whose diagonal entry for $\beta_s$ is therefore $\sum_i(c_{i,s}^\top\hat u_i)^2$. By the form of the residuals in (a), $\hat u_{i,s}-\hat u_{i,t^*}=\Delta_{i,s}-\bar\Delta_{G_i,s}$, so that	
	\[
	\sum_{i=1}^n(c_{i,s}^\top\hat u_i)^2=\frac{1}{n_1^2}\sum_{i:G_i=1}(\Delta_{i,s}-\bar\Delta_{1,s})^2+\frac{1}{n_0^2}\sum_{i:G_i=0}(\Delta_{i,s}-\bar\Delta_{0,s})^2=\frac{\hat C^{(s,s)}_1}{n_1}+\frac{\hat C^{(s,s)}_0}{n_0}=\frac{\hat\sigma^2_s}{n}.
	\]
	Finally, the unrestricted wild cluster bootstrap generates $Y^*_i=X_i\hat\beta+\xi_i\hat u_i$. Since $\sum_ic_{i,s}^\top X_i\hat\beta=\hat\beta_s$, the bootstrap estimate is $\hat\beta^*_s=\hat\beta_s+\sum_i\xi_ic_{i,s}^\top\hat u_i=\hat\theta_s+\sum_i\xi_ia_i(\Delta_{i,s}-\bar\Delta_{G_i,s})=\hat\theta_s+\hat\theta^*_s$, which proves the claim of Remark~\ref{rem:wild}.
\end{proof}

\subsection{Proofs for the asymptotic theory}

\begin{proof}[Proof of Theorem~\ref{thm:fclt}]
	\emph{Step 1: CLT for the influence functions.} Consider $\Tc$ with the metric $\rho_\gamma((s,x),(s',y))=|x-y|^\gamma+\id(s\neq s')$, which induces the same topology as $\rho$. Its covering numbers satisfy $N(\Tc,\rho_\gamma,\eta)\le|\Sc|(\eta^{-1/\gamma}+1)$ for $\eta\in(0,1)$, so that the entropy condition of Lemma~\ref{lem:jm} holds. By Assumption~\ref{ass:sampling}(ii), $|\Delta_{i,s}(x)-\Delta_{i,s}(y)|\le2M_i|x-y|^\gamma$ and $\norm{\Delta_i}_\infty\le\max_s|\Delta_{i,s}(0)|+2M_i$, so that $\ex[\norm{\Delta_i}_\infty^2]<\infty$, the functions $\mu_g$ are $\gamma$-H\"older continuous, and $|\psi_i(u)-\psi_i(v)|\le\tilde M_i\rho_\gamma(u,v)$ with $\tilde M_i=C(M_i+\norm{\Delta_i}_\infty+1)$ and $\ex[\tilde M_i^2]<\infty$. Moreover, $\ex[\psi_i]=0$, because $\ex[G_i(\Delta_i-\mu_1)]=p\,\ex[\Delta_i-\mu_1\mid G_i=1]=0$, and similarly for the second term. By Lemma~\ref{lem:jm}, $n^{-1/2}\sum_i\psi_i\convw\Gp$ in $C(\Tc)$, where $\Gp$ has the covariance kernel of $\psi_i$. Since $G_i(1-G_i)=0$,
	\begin{align*}
	\ex[\psi_{i,s}(x)\psi_{i,s'}(y)]&=\frac{\ex[G_i(\Delta_{i,s}(x)-\mu_{1,s}(x))(\Delta_{i,s'}(y)-\mu_{1,s'}(y))]}{p^2}\\
	&\quad+\frac{\ex[(1-G_i)(\Delta_{i,s}(x)-\mu_{0,s}(x))(\Delta_{i,s'}(y)-\mu_{0,s'}(y))]}{(1-p)^2},
	\end{align*}
	which equals \eqref{eq:covariance}.

	\emph{Step 2: Linearization.} With $V_{n,1}=n^{-1/2}\sum_iG_i(\Delta_i-\mu_1)$ and $V_{n,0}=n^{-1/2}\sum_i(1-G_i)(\Delta_i-\mu_0)$, we have $\sqrt n(\bar\Delta_g-\mu_g)=(n/n_g)V_{n,g}$, and hence
	\[
	\sqrt n(\hat\theta-\theta)-\frac{1}{\sqrt n}\sum_{i=1}^n\psi_i=\Bigl(\frac{n}{n_1}-\frac1p\Bigr)V_{n,1}-\Bigl(\frac{n}{n_0}-\frac{1}{1-p}\Bigr)V_{n,0}.
	\]
	By the argument of Step 1, $V_{n,g}$ converges weakly in $C(\Tc)$ and is therefore $O_\pr(1)$, while $n/n_1\to1/p$ and $n/n_0\to1/(1-p)$ almost surely. This proves \eqref{eq:linearization}.

	\emph{Step 3: Standard errors.} We have 
	\begin{equation*}
		\hat\sigma^2_s(x)=\frac{1}{\hat{p}^2 n} \sum_i G_i (\Delta_{i,s}(x) - \bar\Delta_{1,s}(x))^2 + \frac{1}{(1-\hat{p})^2 n} \sum_i (1 - G_i) (\Delta_{i,s}(x) - \bar\Delta_{0,s}(x))^2
	\end{equation*}
	and
	\[
	\frac1n\sum_{i=1}^nG_i\bigl(\Delta_{i,s}(x)-\bar\Delta_{1,s}(x)\bigr)^2=\frac1n\sum_{i=1}^nG_i\bigl(\Delta_{i,s}(x)-\mu_{1,s}(x)\bigr)^2-\hat p\bigl(\bar\Delta_{1,s}(x)-\mu_{1,s}(x)\bigr)^2.
	\]
	The strong law of large numbers in the separable Banach space $C(\Tc)$ \citep[Chapter~7]{ledoux1991probability}, applied to the i.i.d.\ elements $G_i(\Delta_i-\mu_1)^2$ and $G_i(\Delta_i-\mu_1)$, which have integrable norms, shows that the right-hand side converges uniformly in $(s,x)$ almost surely to $p\,C_1^{(s,s)}(x,x)$. Treating the second group in the same way gives $\norm{\hat\sigma^2-\sigma^2}_\infty\to0$ almost surely, and the claim follows from $|\hat\sigma-\sigma|\le|\hat\sigma^2-\sigma^2|^{1/2}$.
\end{proof}

\begin{proof}[Proof of Corollary~\ref{cor:functionals}]
	Part (a) follows from Theorem~\ref{thm:fclt} and Slutsky's lemma, and the first claim of (b) from the continuous mapping theorem, since $L(\Gp)\sim\Nc_k(0,\Sigma_L)$. For the consistency of $\hat\Sigma_L$, note that
	\[
	\hat\psi_i-\psi_i=G_i\Bigl\{\Bigl(\frac1{\hat p}-\frac1p\Bigr)(\Delta_i-\mu_1)-\frac{\bar\Delta_1-\mu_1}{\hat p}\Bigr\}-(1-G_i)\Bigl\{\Bigl(\frac1{1-\hat p}-\frac1{1-p}\Bigr)(\Delta_i-\mu_0)-\frac{\bar\Delta_0-\mu_0}{1-\hat p}\Bigr\},
	\]
	so that $n^{-1}\sum_i\norm{\hat\psi_i-\psi_i}_\infty^2\to0$ almost surely by the strong law of large numbers. Since $|L(f)|\le\norm{L}\norm{f}_\infty$, the Cauchy-Schwarz inequality and the strong law of large numbers for $L(\psi_i)L(\psi_i)^\top$ yield $\hat\Sigma_L\to\Sigma_L$ almost surely.
\end{proof}

\subsection{Proofs for the bootstrap}

\begin{proof}[Proof of Theorem~\ref{thm:bootstrap}]
	Let $U_i=(U_{i,1},U_{i,0})=(G_i(\Delta_i-\mu_1),(1-G_i)(\Delta_i-\mu_0))$, viewed as a random element of $C(\Tc\times\{1,0\})$. By Step~1 of the proof of Theorem~\ref{thm:fclt}, applied to the components of $U_i$, the $U_i$ satisfy the central limit theorem in $C(\Tc\times\{1,0\})$ with a centered Gaussian limit $\mathbb{U}=(\mathbb{U}_1,\mathbb{U}_0)$. Equivalently, the class of coordinate projections $u\mapsto u(v)$, $v\in\Tc\times\{1,0\}$, is Donsker for the distribution of $U_i$ \citep[Section~2.1]{van1996weak}, and its envelope $\norm{U_i}_\infty$ is square integrable. By the conditional multiplier central limit theorem \citep[Theorem~2.9.6]{van1996weak}, which requires the moment condition on $\xi_1$, the process $\mathbb{U}^*_n=n^{-1/2}\sum_i\xi_iU_i$ satisfies $\mathbb{U}^*_n\convw\mathbb{U}$ conditionally in probability (recall that $\ex[U_i]=0$).
	
	Since $G_i(\Delta_i-\bar\Delta_1)=U_{i,1}-G_i(\bar\Delta_1-\mu_1)$ and $(1-G_i)(\Delta_i-\bar\Delta_0)=U_{i,0}-(1-G_i)(\bar\Delta_0-\mu_0)$, \eqref{eq:bootstrap} yields
	\[
	Z^*=\frac{n}{n_1}\bigl\{\mathbb{U}^*_{n,1}-(\bar\Delta_1-\mu_1)\nu^*_1\bigr\}-\frac{n}{n_0}\bigl\{\mathbb{U}^*_{n,0}-(\bar\Delta_0-\mu_0)\nu^*_0\bigr\},\qquad \nu^*_g=\frac{1}{\sqrt n}\sum_{i=1}^n\xi_i\id(G_i=g).
	\]
	Let $\Psi(u_1,u_0)=u_1/p-u_0/(1-p)$, so that $Z^*=\Psi(\mathbb{U}^*_n)+R^*_n$ with
	\[
	R^*_n=\Bigl(\frac{n}{n_1}-\frac1p\Bigr)\mathbb{U}^*_{n,1}-\Bigl(\frac{n}{n_0}-\frac1{1-p}\Bigr)\mathbb{U}^*_{n,0}-\frac{n}{n_1}(\bar\Delta_1-\mu_1)\nu^*_1+\frac{n}{n_0}(\bar\Delta_0-\mu_0)\nu^*_0.
	\]
	The process $\mathbb{U}^*_n$ is conditionally tight in probability. More specifically, for $M>0$, the function $h_M(f)=\min\{1,(\norm{f}_\infty-M+1)_+\}$ belongs to $\BL$, so that
	\[
	\prs(\norm{\mathbb{U}^*_n}_\infty>M)\le\exs[h_M(\mathbb{U}^*_n)]\convp\ex[h_M(\mathbb{U})]\le\pr(\norm{\mathbb{U}}_\infty>M-1),
	\]
	which is arbitrarily small for large $M$. Together with $\exs[(\nu^*_g)^2]=n_g/n\le1$, $n/n_g\to1/p_g$ and $\norm{\bar\Delta_g-\mu_g}_\infty\to0$ almost surely, this yields $\prs(\norm{R^*_n}_\infty>\eta)\convp0$ for every $\eta>0$. Since $G_i(1-G_i)=0$, $\mathbb{U}_1$ and $\mathbb{U}_0$ are uncorrelated. The covariance kernel of $\Psi(\mathbb{U})$ is $\cov(\mathbb{U}_1)/p^2+\cov(\mathbb{U}_0)/(1-p)^2$, which equals \eqref{eq:covariance}, so that $\Psi(\mathbb{U})$ has the same distribution as $\Gp$. For $h\in\BL(C(\Tc))$ and $\eta>0$, $|h(Z^*)-h(\Psi(\mathbb{U}^*_n))|\le\min\{2,\norm{R^*_n}_\infty\}\le\eta+2\,\id(\norm{R^*_n}_\infty>\eta)$, and hence
	\[
	\sup_{h\in\BL}\bigl|\exs[h(Z^*)]-\ex[h(\Gp)]\bigr|\le c_p\sup_{h\in\BL}\bigl|\exs[h(\mathbb{U}^*_n)]-\ex[h(\mathbb{U})]\bigr|+\eta+2\prs(\norm{R^*_n}_\infty>\eta),
	\]
	where $c_p=1/p+1/(1-p)$, because $h\circ\Psi/c_p\in\BL$ for $h\in\BL$. As $\eta>0$ is arbitrary, the claim follows.
	
	\emph{Conditional tightness and equicontinuity.} For later use, we note two consequences. First, as above, $\prs(\norm{Z^*}_\infty>M)\le\exs[h_M(Z^*)]\convp\ex[h_M(\Gp)]\le\pr(\norm{\Gp}_\infty>M-1)$. Second, for $r>0$, the function $f\mapsto\min\{1,\omega_f(r)\}/2$ belongs to $\BL$, because $|\omega_f(r)-\omega_g(r)|\le2\norm{f-g}_\infty$. Hence, for $\eta\in(0,1]$,
	\[
	\prs\bigl(\omega_{Z^*}(r)>\eta\bigr)\le\eta^{-1}\exs[\min\{1,\omega_{Z^*}(r)\}]\convp\eta^{-1}\ex[\min\{1,\omega_\Gp(r)\}],
	\]
	and the right-hand side tends to zero as $r\downarrow0$ by the uniform continuity of the sample paths of $\Gp$.
\end{proof}

\begin{proof}[Proof of Corollary~\ref{cor:bands}]
	By continuity and compactness, $\inf_{x\in\Tc_0}\sigma(x)>0$, and $\norm{\hat\sigma/\sigma-1}_{\Tc_0}\to0$ almost surely by Theorem~\ref{thm:fclt}. Let $S_n=\sup_{x\in\Tc_0}\sqrt n|\hat\theta(x)-\theta(x)|/\hat\sigma(x)$ and $S^*_n=\sup_{x\in\Tc_0}|Z^*(x)|/\hat\sigma(x)$. The map $f\mapsto\sup_{x\in\Tc_0}|f(x)|/\sigma(x)$ is Lipschitz, and $|\sup_{x\in\Tc_0}|f(x)|/\hat\sigma(x)-\sup_{x\in\Tc_0}|f(x)|/\sigma(x)|\le\norm{f}_\infty\norm{1/\hat\sigma-1/\sigma}_{\Tc_0}$. Hence, Theorems~\ref{thm:fclt} and~\ref{thm:bootstrap} imply $S_n\convw S$ and $S^*_n\convw S$ conditionally in probability, where $S=\sup_{x\in\Tc_0}|\Gp(x)|/\sigma(x)$. As $S$ is the maximum of the centered Gaussian process $(s,x,\iota)\mapsto\iota\Gp_s(x)/\sigma_s(x)$, which has unit variance, on the compact set $\Tc_0\times\{-1,1\}$, its distribution function is continuous by Lemma~\ref{lem:ylvisaker}(a). Lemmas~\ref{lem:bootquantile} and~\ref{lem:quantile} with $\beta=1-\alpha$ yield
	\[
	\pr(S_n\le\hat c_{1-\alpha})\to1-\alpha.
	\]
	This proves (a), since $\theta_s(x)\in\hat{\mathcal{B}}_s(x)$ for all $(s,x)\in\Tc_0$ if and only if $S_n\le\hat c_{1-\alpha}$.
	
	(b) Under the null hypothesis, the test statistic equals $S_n$, so that the rejection probability converges to $\alpha$ by (a). If $\theta_s(x)\neq0$ for some $(s,x)\in\Tc_0$, the test statistic is at least $\sqrt n|\theta_s(x)|/\hat\sigma_s(x)-S_n\convp\infty$, whereas $\hat c_{1-\alpha}=O_\pr(1)$ by Lemma~\ref{lem:bootquantile}, which proves consistency.
	
	(c) On the event $\{S_n\le\hat c_{1-\alpha}\}$, we have $\sqrt n|\hat\theta_s(x)-\theta_s(x)|\le S_n\hat\sigma_s(x)\le\hat c_{1-\alpha}\hat\sigma_s(x)$ for all $(s,x)\in\Tc_0$, and hence every $(s,x)\in\hat R$ satisfies
	\[
	\sqrt n|\theta_s(x)|\ge\sqrt n|\hat\theta_s(x)|-\sqrt n|\hat\theta_s(x)-\theta_s(x)|>\hat c_{1-\alpha}\hat\sigma_s(x)-\hat c_{1-\alpha}\hat\sigma_s(x)=0
	\]
	where the strict inequality is the definition of $\hat R$. Thus,
	\[
	\{S_n\le\hat c_{1-\alpha}\}\subseteq\{\theta_s(x)\neq0\text{ for all }(s,x)\in\hat R\},
	\]
	and (c) follows from $\pr(S_n\le\hat c_{1-\alpha})\to1-\alpha$.
	
	For the band of constant width, replace $\hat\sigma$ and $\sigma$ by one in the above arguments and use Lemma~\ref{lem:ylvisaker}(b) instead of (a).
\end{proof}

\subsection{Proofs for the equivalence tests}

\begin{proof}[Proof of Theorem~\ref{thm:equivalence}]
	Throughout, $Z_n=\sqrt n(\hat\theta-\theta)$ and $Z^*=\sqrt n\hat\theta^*$, restricted to $\Tpre$, $\norm{\cdot}=\norm{\cdot}_{\Tpre}$, and $u=(s,x)$ denotes a generic point of $\Tpre$, with $\theta(u)=\theta_s(x)$, and so on. Recall that $\hat\theta\to\theta$ and $\hat\sigma\to\sigma$ uniformly almost surely (Theorem~\ref{thm:fclt} and the strong law of large numbers in $C(\Tc)$).
	
	\emph{(a) IU test.} Under $H^\infty_0$, there is $u_0\in\Tpre$ with $|\theta(u_0)|\ge\delta$, and by symmetry we may assume $\theta(u_0)\ge\delta$. By \eqref{eq:test_IU}, a rejection implies $\hat\theta(u_0)\le|\hat\theta(u_0)|<\delta-z_{1-\alpha}\hat\sigma(u_0)/\sqrt n\le\theta(u_0)-z_{1-\alpha}\hat\sigma(u_0)/\sqrt n$. As $\sigma(u_0)>0$ by Assumption~\ref{ass:nondeg}, Corollary~\ref{cor:functionals}(a) yields
	\[
	\limsup_{n\to\infty}\pr(\text{reject})\le\lim_{n\to\infty}\pr\Bigl(\frac{\sqrt n(\hat\theta(u_0)-\theta(u_0))}{\hat\sigma(u_0)}<-z_{1-\alpha}\Bigr)=\alpha.
	\]
	Under $H^\infty_1$, $\norm{\hat\theta}\le\hat U_\infty\le\norm{\hat\theta}+z_{1-\alpha}\norm{\hat\sigma}/\sqrt n$ converges almost surely to $d_\infty<\delta$, so that $\pr(\text{reject})\to1$.
	
	Now let $d_\infty=\delta$, let $\Ec=\{u_0\}$, and let $\iota_0=\sgn(\theta(u_0))$. The test rejects if and only if
	\[
	V_n=\max_{u\in\Tpre}\bigl\{\sqrt n(|\hat\theta(u)|-\delta)+z_{1-\alpha}\hat\sigma(u)\bigr\}<0.
	\]
	We show that $V_n-\{\iota_0Z_n(u_0)+z_{1-\alpha}\sigma(u_0)\}\convp0$. Since $\iota_0Z_n(u_0)\convw\Nc(0,\sigma^2(u_0))$ with $\sigma(u_0)>0$, this implies $\pr(\text{reject})\to\pr(N<-z_{1-\alpha})=\alpha$ for $N\sim\Nc(0,1)$. For the lower bound, note that $|\hat\theta(u_0)|\ge\iota_0\hat\theta(u_0)$ and $\iota_0\theta(u_0)=\delta$, so that $V_n\ge\sqrt n(|\hat\theta(u_0)|-\delta)+z_{1-\alpha}\hat\sigma(u_0)\ge\iota_0Z_n(u_0)+z_{1-\alpha}\hat\sigma(u_0)$. For the upper bound, let $\eta>0$ be so small that $\iota_0\theta(u)\ge\delta/2$ for all $u\in U_\eta=\{u\in\Tpre:\rho(u,u_0)<\eta\}$. As $\Ec=\{u_0\}$ and $\Tpre\setminus U_\eta$ is compact, $\kappa_\eta=\delta-\max_{u\notin U_\eta}|\theta(u)|>0$. For $u\notin U_\eta$, the expression in braces is at most $\sqrt n(\norm{\hat\theta-\theta}-\kappa_\eta)+z_{1-\alpha}\norm{\hat\sigma}$, which tends to $-\infty$ almost surely. For $u\in U_\eta$, with probability tending to one, $|\hat\theta(u)|=\iota_0\hat\theta(u)$ and $\iota_0\theta(u)=|\theta(u)|\le\delta$, hence $\sqrt n(|\hat\theta(u)|-\delta)\le\iota_0Z_n(u)$. Consequently, with probability tending to one,
	\[
	0\le V_n-\{\iota_0Z_n(u_0)+z_{1-\alpha}\hat\sigma(u_0)\}\le\omega_{Z_n}(\eta)+z_{1-\alpha}\omega_{\hat\sigma}(\eta).
	\]
	As $\hat\sigma\to\sigma$ uniformly, $\omega_{\hat\sigma}(\eta)\le\omega_\sigma(\eta)+2\norm{\hat\sigma-\sigma}$, and, by the portmanteau theorem, $\limsup_n\pr(\omega_{Z_n}(\eta)\ge\eps)\le\pr(\omega_\Gp(\eta)\ge\eps)$ for every $\eps>0$. Both bounds are arbitrarily small for small $\eta$, which proves the claim.
	
	\emph{(b) Bootstrap test.} Let $\hat d^*_\infty=\norm{\hat\theta^{\mathrm{c}}+\hat\theta^*}$, so that $\hat q^*_\alpha$ is its conditional $\alpha$-quantile. As $\norm{\hat\theta^{\mathrm{c}}}=\delta$, $|\hat d^*_\infty-\delta|\le\norm{Z^*}/\sqrt n$. Choose $M>0$ with $\pr(\norm{\Gp}>M-1)<\alpha/2$. By the conditional tightness of $Z^*$ (proof of Theorem~\ref{thm:bootstrap}), $\prs(\norm{Z^*}>M)<\alpha$ with probability tending to one, and then $\hat q^*_\alpha\in[\delta-M/\sqrt n,\delta+M/\sqrt n]$, as $\alpha<1/2<1-\alpha$. Since $\hat d_\infty\to d_\infty$ almost surely, this proves the claims for $d_\infty>\delta$ and $d_\infty<\delta$.
	
	Now let $d_\infty=\delta$, and let $\Ec^\pm$, $\Ec^\pm(\eps)$, $r(\eps)$ and $\phi'_\theta$ be defined as in Lemma~\ref{lem:supnorm} with $\Kc=\Tpre$, so that $\Ec=\Ec^+\cup\Ec^-$. By Lemma~\ref{lem:supnorm}(c) and Theorem~\ref{thm:fclt}, $T_n=\sqrt n(\hat d_\infty-\delta)\convw T=\phi'_\theta(\Gp)$. The variable $T$ is the maximum of the centered Gaussian process $(u,\iota)\mapsto\iota\Gp(u)$ on the compact set $(\Ec^+\times\{1\})\cup(\Ec^-\times\{-1\})$, whose variance $\sigma^2(u)$ is positive by Assumption~\ref{ass:nondeg}. By Lemma~\ref{lem:ylvisaker}(a), the distribution function of $T$ is continuous. Let $T^*_n=\sqrt n(\hat d^*_\infty-\delta)$, whose conditional $\alpha$-quantile is $\sqrt n(\hat q^*_\alpha-\delta)$, so that the test rejects if and only if $T_n$ is smaller than this quantile. We show that
	\begin{equation}\label{eq:proof_boot_upper}
		\prs\bigl(T^*_n>\phi'_\theta(Z^*)+\eta\bigr)\convp0\qquad\text{for every }\eta>0.
	\end{equation}
	Fix $\eps\in(0,\min\{\eps_0,\delta/2\})$ with $\eps_0$ from Lemma~\ref{lem:supnorm}(a), and consider the event $A_n=\{\norm{\hat\theta^{\mathrm{c}}-\theta}\le\eps/3,\ \norm{Z^*}\le\sqrt n\eps/3\}$. Since $\hat\theta^{\mathrm{c}}=(\delta/\hat d_\infty)\hat\theta\to\theta$ uniformly almost surely and $Z^*$ is conditionally tight, $\prs(A_n^c)\convp0$. On $A_n$, $\hat d^*_\infty\ge\delta-\eps/3$, whereas $|\hat\theta^{\mathrm{c}}(u)+Z^*(u)/\sqrt n|<\delta-\eps/3$ for $u\notin\Ec^+(\eps)\cup\Ec^-(\eps)$. For $u\in\Ec^+(\eps)$, $\hat\theta^{\mathrm{c}}(u)+Z^*(u)/\sqrt n\ge\delta-5\eps/3>0$ and $\hat\theta^{\mathrm{c}}(u)\le\delta$, so that $|\hat\theta^{\mathrm{c}}(u)+Z^*(u)/\sqrt n|\le\delta+Z^*(u)/\sqrt n$, and analogously for $u\in\Ec^-(\eps)$. As in the proof of Lemma~\ref{lem:supnorm}(b), it follows that, on $A_n$,
	\[
	T^*_n\le\max\Bigl\{\sup_{x\in\Ec^+(\eps)}Z^*(x),\ \sup_{x\in\Ec^-(\eps)}(-Z^*(x))\Bigr\}\le\phi'_\theta(Z^*)+\omega_{Z^*}(r(\eps)).
	\]
	Together with the conditional equicontinuity of $Z^*$ (proof of Theorem~\ref{thm:bootstrap}) and $r(\eps)\to0$ as $\eps\downarrow0$ (Lemma~\ref{lem:supnorm}(a)), this proves \eqref{eq:proof_boot_upper}. Since $\phi'_\theta$ is Lipschitz, $\phi'_\theta(Z^*)\convw T$ conditionally in probability. Lemma~\ref{lem:bootquantile}(a) and Lemma~\ref{lem:quantile}(a) with $\beta=\alpha$ now give $\limsup_n\pr(\text{reject})\le\alpha$.
	
	If $\Ec=\{u_0\}$, let $\hat u$ be a maximizer of $|\hat\theta^{\mathrm{c}}|$ on $\Tpre$. As $\hat\theta^{\mathrm{c}}\to\theta$ uniformly and $u_0$ is the unique maximizer of $|\theta|$, $\hat u\to u_0$ and $\sgn(\hat\theta^{\mathrm{c}}(\hat u))=\sgn(\theta(u_0))$ with probability tending to one. Since $|\hat\theta^{\mathrm{c}}(\hat u)|=\delta$, $\norm{\hat\theta^{\mathrm{c}}+\hat\theta^*}\ge\sgn(\hat\theta^{\mathrm{c}}(\hat u))\{\hat\theta^{\mathrm{c}}(\hat u)+\hat\theta^*(\hat u)\}=\delta+\sgn(\hat\theta^{\mathrm{c}}(\hat u))\hat\theta^*(\hat u)$, and hence, with probability tending to one,
	\[
	T^*_n\ge\sgn(\theta(u_0))Z^*(u_0)-|Z^*(\hat u)-Z^*(u_0)|=\phi'_\theta(Z^*)-|Z^*(\hat u)-Z^*(u_0)|.
	\]
	By the conditional equicontinuity of $Z^*$, $\prs(T^*_n<\phi'_\theta(Z^*)-\eta)\convp0$ for every $\eta>0$. Lemma~\ref{lem:bootquantile}(b) and Lemma~\ref{lem:quantile}(b) yield $\liminf_n\pr(\text{reject})\ge\alpha$, and therefore $\pr(\text{reject})\to\alpha$.
	
	\emph{(c) Mean test.} As $L_w$ is a continuous linear functional on $C(\Tpre)$, Corollary~\ref{cor:functionals}(b) yields $\sqrt n(\hat d_{\mathrm{mean}}-d_{\mathrm{mean}})\convw\Nc(0,\sigma^2_{\mathrm{mean}})$ and $\hat\sigma_{\mathrm{mean}}\convp\sigma_{\mathrm{mean}}$. Hence, $\hat U_{\mathrm{mean}}\convp|d_{\mathrm{mean}}|$, which proves the claims for $|d_{\mathrm{mean}}|\neq\tau$. If $d_{\mathrm{mean}}=\tau$ and $\sigma_{\mathrm{mean}}>0$, then $|\hat d_{\mathrm{mean}}|=\hat d_{\mathrm{mean}}$ with probability tending to one, and
	\[
	\pr(\text{reject})=\pr\Bigl(\frac{\sqrt n(\hat d_{\mathrm{mean}}-\tau)}{\hat\sigma_{\mathrm{mean}}}<-z_{1-\alpha}\Bigr)+o(1)\to\alpha;
	\]
	the case $d_{\mathrm{mean}}=-\tau$ is symmetric.
	
	\emph{(d) RMS test.} Let $H=L^2([0,1])^{|\Spre|}$ with the inner product $\langle\cdot,\cdot\rangle_{\mathrm{pre}}$ and the norm $\norm{\cdot}_2=\norm{\cdot}_{2,\mathrm{pre}}$. Under the moment condition $\ex[\int_0^1Y_{i,t}(x)^2\diff x]<\infty$, the influence functions satisfy $\ex[\norm{\psi_i}_2^2]<\infty$. Repeating the proofs of Theorem~\ref{thm:fclt} and Corollary~\ref{cor:functionals} with the central limit theorem and the strong law of large numbers in the separable Hilbert space $H$ \citep[Chapters~7 and~10]{ledoux1991probability} instead of Lemma~\ref{lem:jm} and the strong law in $C(\Tc)$ shows that $Z_n=n^{-1/2}\sum_i\psi_i+o_\pr(1)$ in $H$, $Z_n\convw\Gp$ in $H$, $\norm{\hat\theta-\theta}_2\to0$ and $n^{-1}\sum_i\norm{\hat\psi_i-\psi_i}_2^2\to0$ almost surely. Hence,
	\[
	\sqrt n\bigl(\hat d^2_\RMS-d^2_\RMS\bigr)=2\langle\theta,Z_n\rangle_{\mathrm{pre}}+n^{-1/2}\norm{Z_n}_2^2=\frac{2}{\sqrt n}\sum_{i=1}^n\langle\theta,\psi_i\rangle_{\mathrm{pre}}+o_\pr(1)\convw\Nc(0,\sigma^2_\RMS).
	\]
	Moreover, $|\langle\hat\theta,\hat\psi_i\rangle_{\mathrm{pre}}-\langle\theta,\psi_i\rangle_{\mathrm{pre}}|\le\norm{\hat\theta-\theta}_2\norm{\hat\psi_i}_2+\norm{\theta}_2\norm{\hat\psi_i-\psi_i}_2$, so that the Cauchy-Schwarz inequality and the strong law of large numbers yield $\hat\sigma^2_\RMS\to\sigma^2_\RMS$ almost surely. If $d_\RMS\neq\zeta$, the claims follow from $\hat U^2_\RMS\convp d^2_\RMS$. If $d_\RMS=\zeta$ and $\sigma_\RMS>0$, then
	\[
	\pr(\text{reject})=\pr\Bigl(\frac{\sqrt n(\hat d^2_\RMS-\zeta^2)}{\hat\sigma_\RMS}<-z_{1-\alpha}\Bigr)\to\alpha.
	\]
	
	\emph{Self-normalized test of Remark~\ref{rem:variants}(c).} Since $\varpi$ is independent of the i.i.d.\ data, the permuted sample has the same distribution as the original one, and we may assume that $\varpi$ is the identity. Let $k_\lambda=\lfloor\lambda n\rfloor$, let $n_g(\lambda)$ be the number of units in group $g$ among the first $k_\lambda$ units, and let
	\[
	X_{k,1}=G_k(\Delta_k-\mu_1),\qquad X_{k,0}=(1-G_k)(\Delta_k-\mu_0),\qquad S_{m,g}=\sum_{k=1}^mX_{k,g},\qquad g\in\{0,1\}.
	\]
	Then, for $\lambda\in[\eps,1]$,
	\[
	Z_n(\lambda)=\sqrt n\bigl(\hat\theta^{(\lambda)}-\theta\bigr)=\frac{n}{n_1(\lambda)}\frac{S_{k_\lambda,1}}{\sqrt n}-\frac{n}{n_0(\lambda)}\frac{S_{k_\lambda,0}}{\sqrt n}.
	\]
	For each $g$, the random elements $X_{k,g}$, $k\ge1$, of $H$ are i.i.d.\ and centered with $\ex[\norm{X_{k,g}}_2^2]<\infty$. Hence, $(S_{m,g})_{m\ge1}$ is a martingale in $H$ with respect to its natural filtration, and $(\norm{S_{m,g}}_2)_{m\ge1}$ is a non-negative submartingale by the conditional Jensen inequality. Doob's maximal inequality and the orthogonality of the increments yield
	\[
	\ex[\max_{m\le n}\norm{S_{m,g}}_2^2]\le4\,\ex[\norm{S_{n,g}}_2^2]=4\sum_{k=1}^n\ex[\norm{X_{k,g}}_2^2]=4n\,\ex[\norm{X_{1,g}}_2^2],
	\]
	i.e., $\max_{m\le n}\norm{S_{m,g}}_2=O_\pr(\sqrt n)$. Moreover, $\sup_{\lambda\in[\eps,1]}|n_g(\lambda)/(\lambda n)-p_g|\to0$ almost surely by the strong law of large numbers. As $\psi_k=X_{k,1}/p_1-X_{k,0}/p_0$, consequently,
	\begin{equation}\label{eq:proof_rms}
		\sup_{\lambda\in[\eps,1]}\Bigl\|Z_n(\lambda)-\frac{1}{\lambda\sqrt n}\sum_{k\le k_\lambda}\psi_k\Bigr\|_2=o_\pr(1),\qquad \sup_{\lambda\in[\eps,1]}\norm{Z_n(\lambda)}_2=O_\pr(1).
	\end{equation}
	Let
	\[
	H_n(\lambda)=\sqrt n\bigl(\hat d^2_\RMS(\lambda)-d^2_\RMS\bigr)=2\langle\theta,Z_n(\lambda)\rangle_{\mathrm{pre}}+n^{-1/2}\norm{Z_n(\lambda)}_2^2.
	\]
	By \eqref{eq:proof_rms}, $\sup_{\lambda\in[\eps,1]}|H_n(\lambda)|=O_\pr(1)$. Hence, $\hat d^2_\RMS(1)\convp d^2_\RMS$ and $\hat V_n=O_\pr(n^{-1/2})$, as $\sqrt n\hat V_n=(\int(H_n(\lambda)-H_n(1))^2\nu(\diff\lambda))^{1/2}$. Since the test rejects if and only if $\hat d^2_\RMS(1)-\Qc_\Wb(\alpha)\hat V_n<\zeta^2$, this proves the claims for $d_\RMS\neq\zeta$. Now let $d_\RMS=\zeta$ and $\sigma_\RMS>0$. By \eqref{eq:proof_rms},
	\[
	H_n(\lambda)=\frac{2}{\lambda\sqrt n}\sum_{k\le k_\lambda}\langle\theta,\psi_k\rangle_{\mathrm{pre}}+o_\pr(1)
	\]
	uniformly in $\lambda\in[\eps,1]$. Donsker's theorem for the i.i.d.\ real random variables $2\langle\theta,\psi_k\rangle_{\mathrm{pre}}$, which have mean zero and variance $\sigma^2_\RMS$ \citep{billingsley1999convergence}, yields
	\[
	\{H_n(\lambda)\}_{\lambda\in[\eps,1]}\convw\{\sigma_\RMS\Bb(\lambda)/\lambda\}_{\lambda\in[\eps,1]}\qquad\text{in }\ell^\infty([\eps,1]).
	\]
	By the continuous mapping theorem,
	\[
	\bigl(H_n(1),\sqrt n\hat V_n\bigr)=\Bigl(H_n(1),\Bigl(\int\bigl(H_n(\lambda)-H_n(1)\bigr)^2\nu(\diff\lambda)\Bigr)^{1/2}\Bigr)\convw\sigma_\RMS\bigl(\Bb(1),D\bigr),
	\]
	where $D=\bigl(\int(\Bb(\lambda)/\lambda-\Bb(1))^2\nu(\diff\lambda)\bigr)^{1/2}$. Since $\Bb(\lambda)/\lambda-\Bb(1)=(\Bb(\lambda)-\lambda\Bb(1))/\lambda$ and the Brownian bridge $\Bb(\lambda)-\lambda\Bb(1)$ is independent of $\Bb(1)$ and non-degenerate on $(0,1)$, $D$ is independent of $\Bb(1)$ and $D>0$ almost surely. In particular, $\pr(\hat V_n>0)\to1$. As $d_\RMS=\zeta$, the test rejects if and only if $H_n(1)<\Qc_\Wb(\alpha)\sqrt n\hat V_n$, i.e., on $\{\hat V_n>0\}$, if and only if $\hat M_n=H_n(1)/(\sqrt n\hat V_n)<\Qc_\Wb(\alpha)$. By the continuous mapping theorem, $\hat M_n\convw\Bb(1)/D=\Wb$, which has a continuous distribution. Hence, $\pr(\text{reject})\to\pr(\Wb<\Qc_\Wb(\alpha))=\alpha$.
\end{proof}

\begin{proof}[Proof of the claims on folded normal quantiles in Remark~\ref{rem:variants}(c)]
	Let $\Phi$ and $\phi$ denote the standard normal distribution function and density, let $\delta>0$ and $v>0$ with $q_0=\delta-z_{1-\alpha}\sqrt v\ge0$, and let $F(q)=\Phi((q-\delta)/\sqrt v)-\Phi((-q-\delta)/\sqrt v)$, $q\ge0$, denote the distribution function of the folded normal distribution $\NF(\delta,v)$. As $F$ is continuous and strictly increasing with $F(0)=0$, $Q=\Qc_{\NF(\delta,v)}(\alpha)$ is the unique solution of $F(Q)=\alpha$. Since $F(q_0)=\alpha-\Phi(z_{1-\alpha}-2\delta/\sqrt v)<\alpha$, we have $Q>q_0$. If $v$ is so small that $F(\delta)=1/2-\Phi(-2\delta/\sqrt v)>\alpha$, then $Q<\delta$, and $F'(q)\ge\phi((q-\delta)/\sqrt v)/\sqrt v\ge\phi(z_{1-\alpha})/\sqrt v$ for $q\in[q_0,\delta]$. By the mean value theorem,
	\[
	0<Q-q_0\le\frac{\sqrt v\,\{\alpha-F(q_0)\}}{\phi(z_{1-\alpha})}=\frac{\sqrt v\,\Phi(z_{1-\alpha}-2\delta/\sqrt v)}{\phi(z_{1-\alpha})}.
	\]
	For $v=\sigma^2/n$, the right-hand side is exponentially small in $n$, uniformly in $\sigma$ in compact subsets of $(0,\infty)$. Hence, the critical values of the folded normal versions of (T1) and (T3) exceed $\delta-z_{1-\alpha}\hat\sigma_s(x)/\sqrt n$ and $\tau-z_{1-\alpha}\hat\sigma_{\mathrm{mean}}/\sqrt n$, respectively, by $o_\pr(n^{-1/2})$ (uniformly in $(s,x)\in\Tpre$ for (T1) under Assumption~\ref{ass:nondeg}), and the proofs of Theorem~\ref{thm:equivalence}(a) and (c) apply to these versions with obvious changes.
\end{proof}

\subsection{Proofs for discretely observed curves}

\begin{proof}[Proof of Theorem~\ref{thm:smoothing}]
	We write $d=d_n$ and $h=h_n$. As $h\to0$ and $dh\ge dh^{1+2/r}\to\infty$, the conditions of Lemma~\ref{lem:smoothing} hold for all sufficiently large $n$. Let $\varrho_n=(dh^{1+2/r})^{-1/2}\to0$ and $\Tc_{ab}=\Sc\times[a,b]$. In this proof, $\norm{\cdot}_\infty$ denotes the supremum norm on $[0,1]$ or on $\Tc$, and $\norm{\cdot}$ the supremum norm on $\Tc_{ab}$. Let $\tilde e_{i,s}=(e_{i,s,j}-e_{i,t^*,j})_{j\le d}\in\R^d$, $\tilde e_i=(\tilde e_{i,s})_{s\in\Sc}$, $\bar e_{g,s}=n_g^{-1}\sum_{i:G_i=g}\tilde e_{i,s}$ and $\bar e_g=(\bar e_{g,s})_{s\in\Sc}$, and write $\hat\theta$, $\hat\psi_i$ and $\hat\theta^*$ for the quantities computed from the latent curves $Y_{i,t}$ as in Sections~\ref{sec:estimation} and~\ref{sec:bootstrap}. By linearity of the smoother, which is applied coordinatewise,
	\[
	\tilde\theta_s=S_h\hat\theta_s+S_h(\bar e_{1,s}-\bar e_{0,s}),\qquad \tilde\psi_i=S_h\hat\psi_i+S_h\hat\psi^e_i,\qquad \hat\psi^e_i=\frac{G_i}{\hat p}(\tilde e_i-\bar e_1)-\frac{1-G_i}{1-\hat p}(\tilde e_i-\bar e_0).
	\]
	Let $\mathcal{G}$ denote the $\sigma$-field generated by $G_1,\dots,G_n$, and let $A_n=\{n_g\ge np_g/2,\ g=0,1\}$, whose probability tends to one.
	
	\emph{A moment bound.} By Assumption~\ref{ass:measurement}(iii) and Minkowski's inequality, $\ex[|a^\top\tilde e_{i,s}|^r]\le2^rC_e\norm{a}_2^r$, and hence $\ex[|a^\top\tilde e_{i,s}|^r\mid G_i]\le2^rC_e\norm{a}_2^r/\min\{p,1-p\}$ for all $a\in\R^d$. By Assumption~\ref{ass:measurement}(i) and (ii), the vectors $\tilde e_{i,s}$, $i=1,\dots,n$, are conditionally independent and centered given $\mathcal{G}$. Hence, Lemmas~\ref{lem:rosenthal} and~\ref{lem:smoothing}(c), applied conditionally on $\mathcal{G}$, yield
	\begin{equation}\label{eq:noisebound}
		\ex\Bigl[\Bigl\|S_h\sum_{i=1}^nc_i\tilde e_{i,s}\Bigr\|_\infty^r\Bigm|\mathcal{G}\Bigr]^{1/r}\le C\Bigl(\sum_{i=1}^nc_i^2\Bigr)^{1/2}\varrho_n
	\end{equation}
	for all $s\in\Sc$ and all $\mathcal{G}$-measurable $c\in\R^n$, where $C$ does not depend on $n$ and $c$.
	
	\emph{Estimator.} We have
	\[
	\sqrt n(\tilde\theta_s-\theta_s)=S_hZ_{n,s}+\sqrt n(S_h\theta_s-\theta_s)+S_h\zeta_s,\qquad \zeta_s=\sqrt n(\bar e_{1,s}-\bar e_{0,s})=\sum_{i=1}^nc_i\tilde e_{i,s},
	\]
	with $Z_n=\sqrt n(\hat\theta-\theta)$ and $c_i=\sqrt n\{G_i/n_1-(1-G_i)/n_0\}$. By Lemma~\ref{lem:smoothing}(a), $\norm{S_hZ_n-Z_n}_\infty\le\omega_{Z_n}(h)\convp0$, since $Z_n$ converges weakly in $C(\Tc)$ by Theorem~\ref{thm:fclt}. The second term vanishes uniformly on $[a,b]$ by \eqref{eq:bias}. For the third term, $\sum_ic_i^2=n(1/n_1+1/n_0)\le4/\min\{p,1-p\}$ on $A_n$, so that $\norm{S_h\zeta_s}_\infty=O_\pr(\varrho_n)=o_\pr(1)$ by \eqref{eq:noisebound}. Hence, $\sqrt n(\tilde\theta-\theta)=Z_n+o_\pr(1)$ uniformly on $\Tc_{ab}$, and the conclusions of Theorem~\ref{thm:fclt} for the estimator follow.
	
	\emph{Influence functions.} We show that $n^{-1}\sum_{i=1}^n\norm{\tilde\psi_i-\psi_i}^2\convp0$, with $\psi_i$ from \eqref{eq:psi}. As $n^{-1}\sum_i\norm{\hat\psi_i-\psi_i}^2_\infty\to0$ almost surely (proof of Corollary~\ref{cor:functionals}), it suffices to consider $\tilde\psi_i-\hat\psi_i=(S_h\hat\psi_i-\hat\psi_i)+S_h\hat\psi^e_i$. On $A_n$, each coordinate of $\hat\psi_i$ is $\gamma$-H\"older continuous with constant at most $C(M_i+n^{-1}\sum_kM_k)$, so that Lemma~\ref{lem:smoothing}(a) yields $n^{-1}\sum_i\norm{S_h\hat\psi_i-\hat\psi_i}_\infty^2\le Ch^{2\gamma}n^{-1}\sum_i(M_i+n^{-1}\sum_kM_k)^2\convp0$. Moreover, every coordinate $\hat\psi^e_{i,s}$ is of the form $\sum_kc_k\tilde e_{k,s}$ with $\mathcal{G}$-measurable coefficients satisfying $\sum_kc_k^2\le C$ on $A_n$, uniformly in $i$. By \eqref{eq:noisebound}, $\ex[\norm{S_h\hat\psi^e_i}^2_\infty\mid\mathcal{G}]\le C\varrho_n^2$ on $A_n$, uniformly in $i$, and hence $n^{-1}\sum_i\norm{S_h\hat\psi^e_i}_\infty^2\convp0$. As $n^{-1}\sum_i\psi_i^2\to\sigma^2$ uniformly almost surely, the Cauchy-Schwarz inequality yields $\norm{\tilde\sigma^2-\sigma^2}\convp0$.
	
	\emph{Bootstrap.} The bootstrap process computed from the smoothed curves is
	\[
	\tilde Z^*=\frac{1}{\sqrt n}\sum_{i=1}^n\xi_i\tilde\psi_i=S_hZ^*+S_h\zeta^*,\qquad \zeta^*_s=\frac{1}{\sqrt n}\sum_{i=1}^n\xi_i\hat\psi^e_{i,s},
	\]
	where $Z^*=\sqrt n\hat\theta^*$ is the bootstrap process of the latent curves. Since $\sum_i\xi_iG_i(\tilde e_i-\bar e_1)=\sum_{i:G_i=1}(\xi_i-\bar\xi_1)\tilde e_i$ with $\bar\xi_1=n_1^{-1}\sum_{i:G_i=1}\xi_i$, and similarly for the control group,
	\[
	\zeta^*_s=\sum_{i=1}^nb_i\tilde e_{i,s},\qquad b_i=\frac{\xi_i-\bar\xi_{G_i}}{\sqrt n}\Bigl(\frac{G_i}{\hat p}-\frac{1-G_i}{1-\hat p}\Bigr),
	\]
	where the weights $b_i$ only depend on $(\xi_i,G_i)_{i\le n}$ and satisfy $\sum_ib_i^2=O_\pr(1)$. As the multipliers are independent of the data, \eqref{eq:noisebound} also holds conditionally on the $\sigma$-field generated by $\mathcal{G}$ and $\xi_1,\dots,\xi_n$, with $c=b$. Hence, $\norm{S_h\zeta^*}_\infty=O_\pr(\varrho_n)=o_\pr(1)$, and, for every $\eta>0$, $\prs(\norm{S_h\zeta^*}_\infty>\eta)\convp0$, because $\ex[\prs(\norm{S_h\zeta^*}_\infty>\eta)]=\pr(\norm{S_h\zeta^*}_\infty>\eta)\to0$. Moreover, $\norm{S_hZ^*-Z^*}_\infty\le\omega_{Z^*}(h)$, and $\prs(\omega_{Z^*}(h)>\eta)\convp0$ by the conditional equicontinuity of $Z^*$ (proof of Theorem~\ref{thm:bootstrap}). As $Z^*\convw\Gp$ conditionally in probability by Theorem~\ref{thm:bootstrap}, the same holds for $\tilde Z^*$ on $\Tc_{ab}$, by the argument at the end of the proof of Theorem~\ref{thm:bootstrap}.
	
	\emph{Consequences.} The proofs of Corollaries~\ref{cor:functionals} and~\ref{cor:bands} and of Theorem~\ref{thm:equivalence} only use the conclusions of Theorems~\ref{thm:fclt} and~\ref{thm:bootstrap}, the uniform consistency of the estimator and the standard errors, and $n^{-1}\sum_i\norm{\hat\psi_i-\psi_i}^2\to0$. All of these hold for the quantities computed from the smoothed curves on $\Tc_{ab}$ by the above, and the results carry over.

\end{proof}

\end{document}